%% file: main.tex
\documentclass[12pt,draftclsnofoot,onecolumn]{IEEEtran}
\usepackage{amsmath,amssymb,amsfonts}
\usepackage{algorithmic}
\usepackage{algorithm}
\usepackage{graphicx}
\usepackage{url}
\graphicspath{{figures/}}
\usepackage{tikz}
\usetikzlibrary{positioning,arrows.meta,calc}
\usepackage{cite}

\input{JP_math}

\begin{document}

\title{Carbon-Aware Massive MIMO Base Stations With Chain Muting and Aging-Aware Storage}

\author{Jaebum Park,~\IEEEmembership{Graduate Student Member,~IEEE}, Amitava~Ghosh,~\IEEEmembership{Fellow,~IEEE}, Yuanyuan~Shi,~\IEEEmembership{Member,~IEEE}, and Robert~W.~Heath,~\IEEEmembership{Fellow,~IEEE}%
\thanks{This work was supported in part by a gift from the Nokia Foundation.}%
\thanks{J. Park, Y. Shi, and R. W. Heath are with the Department of Electrical and Computer Engineering, University of California at San Diego, La Jolla, CA 92093, USA (emails: \{jp261, yyshi, rwheathjr\}@ucsd.edu).}%
\thanks{A. Ghosh is with Nokia Standards, Naperville, IL 60563, USA (email: amitava.ghosh@nokia.com).}}

\maketitle

\begin{abstract}
Massive multiple-input multiple-output (MIMO) base stations draw high power at light traffic because transceiver chains and power amplifiers stay biased continuously. Minimizing energy does not necessarily minimize carbon emissions, however, because grid carbon intensity varies widely across the day. Muting unused chains saves power outside busy hours. Site batteries, which cannot export power to the grid, cut evening emissions by storing low-carbon power at midday. We develop CAMIMO, a scheduler that coordinates multi-cell antenna muting, subband power control, and battery charging and discharging under depth-dependent cycle wear. We prove that minimizing slot radio power before scheduling each site battery is globally optimal under nonnegative carbon-adjusted prices, no switching cost, and decoupled cells. An upper bound limits the optimality gap under negative curtailment prices, switching penalties, and inter-cell coupling. Muting cuts emissions with little cycling under narrow price spreads, complements stored midday power during evening gas ramps, and slows battery-capacity growth with array size unless evening load activates every chain. On California grid profiles and simulated traffic, CAMIMO cuts daily carbon emissions by about 40 percent over storage alone and about 20 percent over muting alone.
\end{abstract}


%%%%%%%%%%%%%%%%%%%%%%%%%%%%%%%%%%%%%%%%%%%%
\section{Introduction}\label{sec:intro}
%%%%%%%%%%%%%%%%%%%%%%%%%%%%%%%%%%%%%%%%%%%%

Commercial fifth-generation (5G) massive multiple-input multiple-output (MIMO) base stations draw hundreds of watts of power even when user traffic is light~\cite{PiovesanEtAlMachineLearningAnalyticalPowerConsumption2022,LopezPerezEtAlSurvey5GRadioAccess2022}. Macrocell active antenna units (AAUs) in 5G radio access networks (RANs) integrate 64 or 128 radio-frequency (RF) chains and multi-carrier power amplifiers (MCPAs)~\cite{LopezPerezEtAlSurvey5GRadioAccess2022}, whose static bias dominates off-peak site power~\cite{PiovesanEtAlMachineLearningAnalyticalPowerConsumption2022}. Muting unused chains at low load trades surplus array gain for lower bias power~\cite{FrengerHelmerssonMassiveMIMOMutingDualPolarized2021,SenelEtAlJointTransmitCircuitPowerMinimization2019}. Chain muting alone saves energy only at light traffic, however, whereas evening demand activates chains when electricity in solar-heavy grids is costliest and carbon-intensive~\cite{CAISOOpenAccessSameTimeInformation2026,CAISOEmissions2026,ValenzuelaEtAlDynamicLocationalMarginalEmissions2024}.

Backup batteries at cellular base stations, enlarged beyond the outage reserve, allow operators to shift base-station electricity demand across the day within two limits, the absence of grid export and the wear of the cells under cycling~\cite{ElAmineEtAlBatteryAwareGreenCellularNetworks2021,TangEtAlReusingBackupBatteriesBESSPower2021}. Utility alternating-current (AC) power passes through unidirectional $-48$~V direct-current (DC) rectifiers~\cite{ETSIEN300132PowerSupplyInterface2024} to feed the radio and charge a lithium-ion (Li-ion) battery~\cite{ElAmineEtAlBatteryAwareGreenCellularNetworks2021}. Lacking grid-tie inverters, anti-islanding relays, and export agreements, base-station batteries power only the local BS without injecting power into the grid~\cite{TangEtAlReusingBackupBatteriesBESSPower2021}. Capacity above the outage reserve can store low-carbon midday power for evening peaks when daily cell wear is controlled~\cite{XuEtAlFactoringCycleAgingCostBatteries2018}.

Power grids with high renewable penetration experience wide daily swings in wholesale electricity prices and carbon dioxide (\COtwo) emission rates~\cite{OlsenKirschenProfitableEmissionsReducingEnergyStorage2020,ValenzuelaEtAlDynamicLocationalMarginalEmissions2024}. Grid carbon intensity measures \COtwo{} emitted per kWh and varies hourly with generator dispatch. When midday solar supply exceeds electricity demand in solar-rich regions such as California, the grid operator orders solar plants to reduce output, a practice called curtailment. The wholesale price at a grid node is called the locational marginal price (LMP), which falls near zero or turns negative during curtailment~\cite{CAISOOpenAccessSameTimeInformation2026}. After sunset, gas turbines raise California system-average \COtwo{} intensity to $1.5$ to $3$ times midday levels~\cite{CAISOEmissions2026}. Charging on prices alone can raise net \COtwo{} when off-peak fossil power incurs conversion losses~\cite{CarsonNovanPrivateSocialEconomicsBulk2013,KeskeEtAlOptimalEconomicEnvironmentalArbitrage2024}, so net emissions depend on both how much power a BS draws and when it draws it.

Cellular energy-saving studies reduce base-station power through sleep modes and subarray muting, although they optimize unweighted energy in isolated slots without storage or grid carbon signals. Affine BS power models~\cite{AuerEtAlHowMuchEnergyNeeded2011} motivated multi-depth sleep modes~\cite{WuEtAlEnergyEfficientBaseStationsSleepMode2015,LopezPerezEtAlSurvey5GRadioAccess2022,RengaEtAlTradingOffDelayEnergySaving2023}. Measurements on 64-transceiver 5G AAUs showed that deactivating carriers left shared MCPAs energized~\cite{PiovesanEtAlMachineLearningAnalyticalPowerConsumption2022}, whereas system-level evaluations of dual-polarized subarray muting reported low-load power savings up to $30\%$ while preserving sector beamwidth~\cite{FrengerHelmerssonMassiveMIMOMutingDualPolarized2021}, and recent controllers combined symbol shutdown with antenna selection~\cite{PeschieraEtAlOptimizingTimeSpacePowerDomain2026}. None of these radio adaptations accounts for site batteries, electricity prices, or grid carbon intensity.

Massive MIMO power models characterize how muting transceiver chains trades hardware bias savings for array-gain loss under static electricity supply. Early massive MIMO studies showed coherent array gain and channel hardening when only radiated power was penalized~\cite{MarzettaNoncooperativeCellularWirelessUnlimited2010,RusekEtAlScalingUpMIMOOpportunities2013}, while circuit-power models showed energy efficiency peaking at a finite active antenna count~\cite{BjornsonEtAlOptimalDesignEnergyEfficientMultiUser2015}. Under downlink zero-forcing (ZF) signal-to-interference-plus-noise ratio (SINR) targets, single-slot power minimization yielded a closed-form antenna rule and a monotone multi-cell fixed point~\cite{SenelEtAlJointTransmitCircuitPowerMinimization2019}. Subsequent work adapted active antennas across a 24-hour load profile~\cite{HossainEtAlEnergySavingGameMassiveMIMO2018} or switched distributed virtualized RAN radio units among MIMO, single-input multiple-output (SIMO), and sleep modes~\cite{ParkChaeEnergyEfficiencyOptimizationDistributedMIMO2026}, without examining how evening muting caps battery discharge or changes sizing.

Power-systems storage studies model depth-dependent lithium-ion cycle wear and grid carbon pricing for market arbitrage, yet they treat site demand as fixed and allow power export to the grid. Because Li-ion wear grows nonlinearly with cycle depth, one deep cycle consumes more life than several shallow cycles delivering equal energy~\cite{XuEtAlFactoringCycleAgingCostBatteries2018}. Adapted from fatigue analysis, Rainflow cycle counting decomposes an irregular state-of-charge (SoC) trajectory into individual cycles of specific depths~\cite{AmzallagEtAlStandardizationRainflowCountingMethodFatigue1994}, and piecewise-linear segments embed that wear cost into linear programming (LP) and mixed-integer linear programming (MILP) dispatch~\cite{XuEtAlFactoringCycleAgingCostBatteries2018,LiEtAlStorageLikeDevicesLoadLeveling2015}. Marginal emission estimators~\cite{HawkesEstimatingMarginalCO2EmissionsRates2010,SilerEvansEtAlMarginalEmissionsFactorsUSElectricity2012,ValenzuelaEtAlDynamicLocationalMarginalEmissions2024}, carbon-aware market arbitrage~\cite{OlsenKirschenProfitableEmissionsReducingEnergyStorage2020,KeskeEtAlOptimalEconomicEnvironmentalArbitrage2024}, and net-metered behind-the-meter co-optimization~\cite{AlahmedTongCoOptimizingBehindTheMeterResources2023} all permit grid export that cellular rectifiers prohibit~\cite{ElAmineEtAlBatteryAwareGreenCellularNetworks2021,TangEtAlReusingBackupBatteriesBESSPower2021}.

Prior work has combined energy storage and carbon awareness in computing and cellular networks without modeling massive MIMO chain muting. Datacenter controllers shifted delay-tolerant workloads across hours~\cite{RadovanovicEtAlCarbonAwareComputingDatacenters2023}, whereas cellular networks serve interactive traffic via small-cell switching~\cite{YangEtAlCarbonNeutralizedJointUserAssociation2023}, renewable energy cooperation~\cite{ChiaEtAlEnergyCooperationCellularNetworksRenewable2013}, smart-grid coordinated multipoint~\cite{XuZhangCoMPMeetsSmartGrid2015}, and two-scale power trading~\cite{WangEtAlTwoScaleStochasticControlIntegrated2018}. Other BS studies reused backup batteries under empirical health bounds or empty-slot sleep~\cite{ElAmineEtAlBatteryAwareGreenCellularNetworks2021,TangEtAlReusingBackupBatteriesBESSPower2021,MaEtAlOptimalConfigurationBaseStationEnergy2022} or optimized hybrid-energy carbon efficiency on fixed arrays~\cite{ZhangEtAlCollaborativeEnergyCommunicationResources2026}. Our preliminary letter~\cite{ParkEtAlCarbonAwareBatteryScheduling2026} scheduled subband activation and wear-free batteries on fixed arrays and proved exact two-stage separation under nonnegative carbon-adjusted prices, leaving open multi-segment wear, switching penalties, negative-price gaps, and array-scaled battery sizing.

Unidirectional DC rectifiers couple chain muting to battery discharge, since battery discharge cannot exceed the instantaneous BS load and evening chain muting tightens the discharge ceiling. Electronic chain muting saves amplifier bias power without battery wear, whereas battery shifting incurs conversion losses and depth-dependent wear. We therefore ask whether minimizing slot radio power sacrifices multi-hour battery savings instead of requiring a 24-hour multi-cell MILP.

In this paper, we develop a three-stage scheduling framework, called CAMIMO, that jointly controls massive MIMO chain muting and battery storage while accounting for operational grid carbon emissions and battery cycle aging. CAMIMO plans one day ahead over 15-minute slots from deterministic traffic, wholesale LMP, and carbon-intensity profiles to minimize carbon-adjusted wholesale grid charges, piecewise-linear Rainflow wear, and chain-switching energy subject to per-zone ergodic ZF rate targets under orthogonal multi-cell pilots:
\begin{itemize}
  \item We extend two-stage radio-and-storage separation to multi-cell massive MIMO subarray muting with non-exporting Rainflow batteries and derive a signed-price gap bound (Proposition~\ref{prop:separation}, \secref{sec:proposed}). Using charge-discharge pruning, we prove that minimizing slot radio power before scheduling each site battery is globally optimal under nonnegative carbon-adjusted prices, zero switching cost, and decoupled cells and bound the optimality gap under negative curtailment prices, switching penalties, or inter-cell coupling.
  \item We design the three-stage CAMIMO scheduler (Algorithm~\ref{alg:camimo}, \secref{sec:proposed}). The scheduler first minimizes radio power in each slot through chain muting, subband allocation, and power control, then schedules each site battery under depth-dependent cycle wear, and finally refines the radio schedule with the shadow prices of the non-export constraint when the separation conditions of Proposition~\ref{prop:separation} fail. Single-cycle wear analysis~\cite{XuEtAlFactoringCycleAgingCostBatteries2018} (Proposition~\ref{prop:sizing}(i)) and seasonal sweeps (\secref{sec:results}) show that muting substitutes for shallow cycling under narrow spreads and complements midday energy shifting during evening gas ramps.
  \item We show that when the power-minimizing active chain count lies below the total number of installed RF chains, the battery capacity required to shift evening load grows with array size only through passive per-transceiver draw, since active power-amplifier (PA) bias draw no longer scales with the array (Proposition~\ref{prop:sizing}(ii), \secref{sec:results}), specializing single-cell ZF muting and AAU models~\cite{PiovesanEtAlMachineLearningAnalyticalPowerConsumption2022,SenelEtAlJointTransmitCircuitPowerMinimization2019} across feasible 32- to 128-chain arrays.
\end{itemize}

Our paper differs from prior work in several ways. Unlike single-slot massive MIMO muting~\cite{SenelEtAlJointTransmitCircuitPowerMinimization2019,PeschieraEtAlOptimizingTimeSpacePowerDomain2026}, load-following antenna selection without storage~\cite{HossainEtAlEnergySavingGameMassiveMIMO2018}, wholesale Rainflow and carbon arbitrage~\cite{XuEtAlFactoringCycleAgingCostBatteries2018,OlsenKirschenProfitableEmissionsReducingEnergyStorage2020}, and grid-exporting BS trading~\cite{WangEtAlTwoScaleStochasticControlIntegrated2018,XuZhangCoMPMeetsSmartGrid2015}, we resolve the unidirectional load-ceiling coupling between discrete massive MIMO states and multi-segment battery wear. Relative to BS battery schedulers with empirical health bounds or empty-slot sleep~\cite{ElAmineEtAlBatteryAwareGreenCellularNetworks2021,TangEtAlReusingBackupBatteriesBESSPower2021,MaEtAlOptimalConfigurationBaseStationEnergy2022} and our wear-free fixed-array letter~\cite{ParkEtAlCarbonAwareBatteryScheduling2026}, we incorporate massive MIMO muting and Rainflow wear, prove decoupled separation under wear with a signed-price gap bound, add Stage~3 refinement, and characterize array-scaled battery sizing.

Simulations on a four-season California grid and cellular mobility benchmark confirm large operational cost, grid-carbon, and battery-lifetime gains (\secref{sec:results} and \secref{sec:discussion}). Over 100 instances on a 7-cell 64-chain cluster with $15$~kWh LFP packs, CAMIMO cuts grid \COtwo{} by $37.7\%$ over storage alone and $20.3\%$ over muting alone, raises estimated LFP life from $14.7$ to $16.3$~years, and has the lowest cost and emissions in each season. At $\rho = 100$~USD/t\COtwo{} on 128-chain arrays, $10$~kWh batteries with muting cut \COtwo{} by $46.2\%$ over $30$~kWh always-on packs, while unidirectional rectifiers capture $94.9\%$ of idealized export \COtwo{} savings.

The remainder of this paper is organized by model, analysis, numerical evaluation, and practical deployment considerations. \secref{sec:system_model} presents the system model, \secref{sec:problem} formulates the problem and relaxation, \secref{sec:proposed} develops separation, sizing, and CAMIMO, \secref{sec:results} reports simulations, \secref{sec:discussion} discusses deployment, and \secref{sec:conclusion} concludes.

Throughout this paper, bold lowercase letters denote column vectors, bold uppercase letters denote matrices, plain letters denote scalars, and calligraphic letters denote sets. Bold collections keep case, $\mathbf{A}^*$ and $\mathbf{A}^{\Trans}$ are conjugate transpose and transpose, $\mathcal{CN}(\mathbf{0}, \bR)$ denotes a circularly symmetric complex Gaussian vector of covariance $\bR$, $|\mathcal{A}|$ is cardinality, and $(x)_+ = \max(x, 0)$.
%%%%%%%%%%%%%%%%%%%%%%%%%%%%%%%%%%%%%%%%%%%%
\section{System model}\label{sec:system_model}
%%%%%%%%%%%%%%%%%%%%%%%%%%%%%%%%%%%%%%%%%%%%

\begin{figure}[t]
\centering
\includegraphics[width=\linewidth]{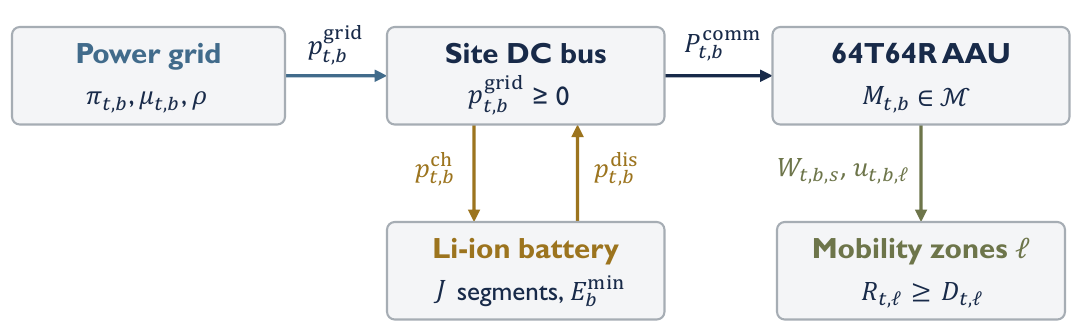}
\caption{Architecture of a carbon-aware massive MIMO base station $b \in \cB$ in slot $t \in \cT$. Grid import $\pgrid_{t,b} \ge 0$ and $J$-segment battery flows $(\pch_{t,b},\pdis_{t,b})$ supply AAU power $\Pcomm_{t,b}$ over a non-exporting DC bus. The AAU activates $M_{t,b} \in \cM$ of $\Mmax$ chains and allocates bandwidths $W_{t,b,s}$ and PSDs $u_{t,b,\ell}$ to meet zone rate targets $D_{t,\ell}$ while keeping battery energy above $\Emin_b$.}
\label{fig:system_model}
\end{figure}

In this section, we present the wireless, hardware, battery-aging, and power-grid models needed to evaluate massive MIMO chain muting alongside carbon-aware storage. \secref{sec:sys_layout} and \secref{sec:sys_channel} define radio allocation and rate constraints. \secref{sec:sys_aau} describes AAU power, cycle wear, and the non-exporting DC bus (\figref{fig:system_model}). \secref{sec:sys_grid} defines grid prices and carbon intensity. \tabref{tab:notation} collects the notation.

\begin{table}[t]
\centering
\caption{Summary of primary system notation.}
\label{tab:notation}
{\footnotesize
\begin{tabular}{ll}
\hline
Symbol & Definition \\
\hline
$b \in \cB$, $t \in \cT$, $\ell \in \cL$, $s \in \cS_{t,b}$ & BS ($|\cB|=B$), slot ($|\cT|=T$), zone ($|\cL|=L$), and subband indices \\
$M_{t,b} \in \cM$, $\Mmax$, $K_{t,b,s} \le \Kmax$ & Active and installed chains at BS $b$, co-scheduled zones on subband $s$ \\
$W_{t,b,s}$, $u_{t,b,\ell}$ & Subband bandwidth [Hz] and transmit power spectral density [W/Hz] \\
$D_{t,\ell}$, $R_{t,\ell}$ & Requested and delivered zone data rates [bit/s] \\
$\Pfix(\Mmax)$, $\Pchain$, $\Pcomm_{t,b}$, $\Ptx_{t,b}$ & Installed floor, active-chain, total site, and radiated RF power [W] \\
$\Erate_b$, $\Emin_b$, $\Euse_b$ & Rated, backup-reserve, and usable battery energy [Wh] \\
$e_{t,b,j}$, $\cdeg_{b,j}$ & Segment-$j$ stored energy [Wh] and wear cost [USD/Wh] \\
$\pi_{t,b}$, $\mu_{t,b}$, $\rho$ & Grid price [USD/kWh], intensity [kg\COtwo/kWh], carbon price [USD/t\COtwo] \\
\hline
\end{tabular}}
\end{table}

%=====================================================================%
\subsection{Network layout and subband grouping}\label{sec:sys_layout}
%=====================================================================%

We consider a multi-cell time-division duplex (TDD) network whose base stations serve square mobility zones over 15-minute scheduling intervals, matching the settlement interval of the wholesale electricity market. Let $\cB = \{1,\dots,B\}$ index the $B$ BSs and $\cT = \{1,\dots,T\}$ index the $T$ slots of duration $\tau > 0$ hours. Following~\cite{ParkChaeEnergyEfficiencyOptimizationDistributedMIMO2026,ParkEtAlCarbonAwareBatteryScheduling2026}, the region comprises $L$ square zones $\ell \in \cL = \{1,\dots,L\}$. Each zone aggregates its users into a single-antenna receiver at the zone center served by its nearest BS $b \in \cB$ ($\cL_b \subseteq \cL$), with active set $\cL_{t,b} = \{\ell \in \cL_b : D_{t,\ell} > 0\}$ ($N_{t,b} = |\cL_{t,b}|$) requesting $D_{t,\ell} > 0$~bit/s. The nominal benchmark uses deterministic day-ahead traffic and electricity profiles~\cite{OlsenKirschenProfitableEmissionsReducingEnergyStorage2020,XuEtAlFactoringCycleAgingCostBatteries2018}, with forecast errors evaluated in \secref{sec:res_stress}.

Each BS operates over a wideband carrier and houses an active antenna unit with discrete subarray activation states and orthogonal multi-user subbands. Let $\Wtot > 0$ denote system bandwidth in Hz and $\Mmax$ the installed chains per BS. In slot $t$, BS $b$ activates $M_{t,b} \in \cM = \{0\} \cup \cMact$ chains for subarray set $\cMact \subseteq \{\Mmin, \dots, \Mmax\}$ ($M_{t,b} = 0$ only when $N_{t,b} = 0$). When $N_{t,b} \ge 1$, BS $b$ orders $\cL_{t,b}$ by descending large-scale gain into $S_{t,b} = \lceil N_{t,b} / \Kmax \rceil$ subbands $s \in \cS_{t,b} = \{1,\dots,S_{t,b}\}$ of size $K_{t,b,s} = |\cL_{t,b,s}| \in \{1,\dots,\Kmax\}$ ($\Kmax < \Mmin$). Within each cell the subbands are orthogonal, while all neighboring BSs reuse the total bandwidth $\Wtot$, so subband bandwidths $W_{t,b,s} > 0$ satisfy
\begin{align}
  \sum_{s \in \cS_{t,b}} W_{t,b,s} \le \Wtot, \qquad \forall t \in \cT,\ b \in \cB.
  \label{eq:sys_bw}
\end{align}

%=====================================================================%
\subsection{Downlink signal and channel model}\label{sec:sys_channel}
%=====================================================================%

In the downlink, each BS serves the zones of each subband with linear zero-forcing (ZF) precoding over Rayleigh fading channels. Let $g_{b',\ell} > 0$ denote large-scale gain from BS $b' \in \cB$ to single-antenna zone $\ell \in \cL_{t,b,s}$. Small-scale Rayleigh fading $\bh_{t,b',\ell} \in \mathbb{C}^{M_{t,b'} \times 1}$ has independent and identically distributed (IID) $\mathcal{CN}(0, 1)$ entries, giving channel $\bg_{t,b',\ell} = \sqrt{g_{b',\ell}}\,\bh_{t,b',\ell}$. We evaluate ergodic rates over each 15-minute slot~\cite{SenelEtAlJointTransmitCircuitPowerMinimization2019,PeschieraEtAlOptimizingTimeSpacePowerDomain2026}. With data symbol $\varsigma_{t,b,\ell} \sim \mathcal{CN}(0,1)$, unit-expected-norm ZF precoder $\bff_{t,b,\ell} \in \mathbb{C}^{M_{t,b} \times 1}$ from uplink minimum mean-square error (MMSE) channel state information (CSI), and RF power $p^{\mathsf{tx}}_{t,b,\ell} \ge 0$~W, transmitting $\bx_{t,b,s} = \sum_{\ell' \in \cL_{t,b,s}} \sqrt{p^{\mathsf{tx}}_{t,b,\ell'}}\,\bff_{t,b,\ell'}\,\varsigma_{t,b,\ell'}$ over $\mathcal{CN}(0, \No W_{t,b,s})$ noise $v_{t,\ell}$ of one-sided PSD $\No > 0$~W/Hz yields the signal received at zone $\ell \in \cL_{t,b,s}$,
\begin{align}
  y_{t,\ell} = \bg_{t,b,\ell}^* \bx_{t,b,s} + \sum_{b' \in \cB \setminus \{b\}} \bg_{t,b',\ell}^* \bx_{t,b',s} + v_{t,\ell}.
  \label{eq:sys_rx}
\end{align}

Mutually orthogonal uplink pilot sets across neighboring cells eliminate pilot contamination and yield a tractable deterministic-equivalent ergodic downlink rate expression. We assume one orthogonal pilot dimension per scheduled zone across neighboring cells sharing a subband in each coherence block, up to $28$ in the nominal cluster. The rates in~\eqref{eq:sys_rate} describe the data phase; pilot overhead and the downlink TDD duty factor are not included. Let $\vartheta_{b,\ell} \in (0, 1]$ denote the uplink MMSE estimation quality factor~\cite{SenelEtAlJointTransmitCircuitPowerMinimization2019}, $u_{t,b,\ell} = p^{\mathsf{tx}}_{t,b,\ell} / W_{t,b,s} \ge 0$ the transmit PSD in W/Hz, and $\bar{u}_{t,b',s} = \sum_{\ell' \in \cL_{t,b',s}} u_{t,b',\ell'}$ the co-channel PSD from BS $b' \ne b$ on subband $s$ ($0$ if $s \notin \cS_{t,b'}$), which is exact under common subband boundaries and approximates overlap when subband widths differ (\secref{sec:disc_hardware}). Collecting $\bM_t$ and $\bu_t$, the deterministic-equivalent ergodic SINR at zone $\ell \in \cL_{t,b,s}$ is~\cite{SenelEtAlJointTransmitCircuitPowerMinimization2019}
\begin{align}
  \SINR_{t,\ell}\!\left(\bM_t, \bu_t\right) = \frac{(M_{t,b} - K_{t,b,s})\,\vartheta_{b,\ell}\,g_{b,\ell}\,u_{t,b,\ell}}{\No + (1 - \vartheta_{b,\ell})\,g_{b,\ell} \sum_{\ell' \in \cL_{t,b,s}} u_{t,b,\ell'} + \sum_{b' \in \cB \setminus \{b\}} g_{b',\ell}\,\bar{u}_{t,b',s}}.
  \label{eq:sys_sinr}
\end{align}

Delivered user data rates are constrained between each zone's slot demand and a configurable over-provisioning ceiling. Rearranging $\SINR_{t,\ell}(\bM_t, \bu_t) = 2^{D_{t,\ell}/W_{t,b,s}} - 1$ for fixed $(\bM_t, \bW_t)$ yields $(\bI - \mathbf{A}_t)\bu_t = \boldsymbol{\eta}_t$ with $\mathbf{A}_t \ge \mathbf{0}$, where $\bI - \mathbf{A}_t$ is a nonsingular M-matrix whenever $\mathbf{A}_t$ has spectral radius below one, giving the minimal nonnegative PSD $\bu_t$ via M-matrix inversion~\cite{SenelEtAlJointTransmitCircuitPowerMinimization2019}. With over-provisioning cap $\epscap \in [0, +\infty]$, $R_{t,\ell} = W_{t,b,s} \log_2(1 + \SINR_{t,\ell}(\bM_t, \bu_t))$ satisfies
\begin{align}
  D_{t,\ell} \le W_{t,b,s} \log_2\!\left(1 + \SINR_{t,\ell}\!\left(\bM_t, \bu_t\right)\right) \le (1 + \epscap)\,D_{t,\ell}, \qquad \forall \ell \in \cL_{t,b}.
  \label{eq:sys_rate}
\end{align}

Total radiated RF power at each BS is bounded by a linear output ceiling per active transceiver chain. Muting active subarrays reduces both coherent array gain $(M_{t,b} - K_{t,b,s})$ in~\eqref{eq:sys_sinr} and maximum RF power, since with full-array limit $\Pbsmax > 0$ and per-chain PA limit $\Ppamax = \Pbsmax / \Mmax > 0$~W/chain~\cite{PeschieraEtAlOptimizingTimeSpacePowerDomain2026}, radiated RF power $\Ptx_{t,b}$ obeys
\begin{align}
  \Ptx_{t,b} = \sum_{s \in \cS_{t,b}} \sum_{\ell \in \cL_{t,b,s}} W_{t,b,s}\,u_{t,b,\ell} \le \Ppamax\,M_{t,b}, \qquad \forall t \in \cT,\ b \in \cB.
  \label{eq:sys_pa_cap}
\end{align}

%=====================================================================%
\subsection{Active antenna power and battery aging models}\label{sec:sys_aau}
%=====================================================================%

Separating fixed transceiver cascade power from active power-amplifier bias draw allows us to quantify the electrical power saved when RF chains are muted~\cite{PiovesanEtAlMachineLearningAnalyticalPowerConsumption2022,PeschieraEtAlOptimizingTimeSpacePowerDomain2026}. Let $P_0 + P_{\mathsf{BB}} > 0$ denote site cooling, power-supply, and baseband draw in W. Each installed RF transceiver cascade draws $\Ptran \ge 0$~W continuously during fast channel muting~\cite{PiovesanEtAlMachineLearningAnalyticalPowerConsumption2022}, forming $\Pfix(\Mmax) = P_0 + P_{\mathsf{BB}} + \Ptran \Mmax$. With static bias $\Pchain > 0$~W saved per muted MCPA chain, inverse PA efficiency slope $\lamPA > 1$, empty-slot sleep draw $\Psleep \in (0, \Pfix(\Mmax)]$, and switching energy $\betasw \ge 0$~Wh/chain ($\betasw = 0$ under electronic gating over 15-minute slots), electrical BS power $\Pcomm_{t,b}$ ($\Psleep$ when $M_{t,b} = 0$) is
\begin{align}
  \Pcomm_{t,b}\!\left(M_{t,b}, \Ptx_{t,b}\right) = \Pfix(\Mmax) + \Pchain M_{t,b} + \lamPA\Ptx_{t,b}\ \ (M_{t,b} \in \cMact),\quad \Pcomm_{t,b}(0, 0) = \Psleep.
  \label{eq:sys_aau}
\end{align}

Modeling depth-dependent lithium-ion cycle wear through piecewise-linear Rainflow segments~\cite{XuEtAlFactoringCycleAgingCostBatteries2018} allows the scheduler to discharge stored energy without prematurely aging the battery. Let $\Erate_b \ge 0$ denote rated capacity in Wh, $\Emin_b = \thetar \Erate_b$ backup reserve ($\thetar \in [0, 1)$), and $\Euse_b = (1 - \thetar) \Erate_b$ usable capacity. Under Rainflow counting~\cite{AmzallagEtAlStandardizationRainflowCountingMethodFatigue1994}, a cycle of depth $\delta \in [0, 1]$ consumes a fraction $\Phi(\delta) = \kappa_{\mathsf{chem}} \delta^{\beta_{\mathsf{chem}}}$ ($\kappa_{\mathsf{chem}} > 0, \beta_{\mathsf{chem}} > 1$) of cycle life to $80\%$ retained capacity. Experimental fitting for nickel-manganese-cobalt (NMC) cells gives $3{,}000$ cycles at $\delta = 0.80$ ($\kappa_{\mathsf{chem}} = 5.24\times 10^{-4}, \beta_{\mathsf{chem}} = 2.03$)~\cite{XuEtAlFactoringCycleAgingCostBatteries2018}, whereas for stationary telecom LFP packs we assume $6{,}000$ cycles at $\delta = 0.80$ by halving $\kappa_{\mathsf{chem}}$ to $2.62\times 10^{-4}$ at $\beta_{\mathsf{chem}} = 2.03$. Since $\beta_{\mathsf{chem}} > 1$, one $60\%$ cycle causes $3^{\beta_{\mathsf{chem}} - 1}$ times the wear of three $20\%$ cycles~\cite{XuEtAlFactoringCycleAgingCostBatteries2018}. For $\Erate_b > 0$, partitioning $\Euse_b$ into $J$ segments $j \in \cJ = \{1,\dots,J\}$ of size $\bar{e}_{b,j} = \Euse_b / J$, with efficiencies $\eta_{\mathrm{c}}, \eta_{\mathrm{d}} \in (0, 1]$ and replacement cost $R_{\mathsf{pack},b} = c_{\mathsf{pack}} \Erate_b / 1000$~USD, gives wear costs $0 \le \cdeg_{b,1} < \dots < \cdeg_{b,J}$ in USD/Wh~\cite{XuEtAlFactoringCycleAgingCostBatteries2018}:
\begin{align}
  \cdeg_{b,j} = \frac{R_{\mathsf{pack},b}}{\eta_{\mathrm{d}}\,\bar{e}_{b,j}} \left[\Phi\!\left(\frac{j\,\bar{e}_{b,j}}{\Erate_b}\right) - \Phi\!\left(\frac{(j-1)\,\bar{e}_{b,j}}{\Erate_b}\right)\right], \qquad \forall j \in \cJ.
  \label{eq:sys_cdeg}
\end{align}

We model each site battery by its segment energies and its charge and discharge powers under a unidirectional rectifier supplying the $-48$~V direct-current site interface~\cite{ETSIEN300132PowerSupplyInterface2024}. Grid export is excluded by the assumed rectifier architecture and supply agreement~\cite{ElAmineEtAlBatteryAwareGreenCellularNetworks2021,TangEtAlReusingBackupBatteriesBESSPower2021}. Without grid-export agreements, $\pgrid_{t,b} \ge 0$ bounds net discharge $\pdis_{t,b} - \pch_{t,b} \le \Pcomm_{t,b}$. Let $\pch_{t,b,j}, \pdis_{t,b,j} \ge 0$ denote segment-$j$ powers in W with energy $e_{t,b,j} \in [0, \bar{e}_{b,j}]$~Wh, pack energy $E_{t,b} = \Emin_b + \sum_{j=1}^J e_{t,b,j}$, and totals $\pch_{t,b} = \sum_{j=1}^J \pch_{t,b,j}$ and $\pdis_{t,b} = \sum_{j=1}^J \pdis_{t,b,j}$. The C-rate $\gamma_{\mathrm{C}} > 0$ in $\text{h}^{-1}$ is the maximum charge or discharge power per unit of rated capacity, giving limits $P^{\mathsf{ch}}_{\mathsf{max},b} = P^{\mathsf{dis}}_{\mathsf{max},b} = \gamma_{\mathrm{C}} \Erate_b$. The binary $z_{t,b} \in \{0, 1\}$ equals one in a slot where the battery may charge and zero in a slot where it may discharge. Since $\Phi(\delta)$ is convex, segment costs in~\eqref{eq:sys_cdeg} increase with $j$, so a cost-minimizing schedule discharges shallow segments first~\cite{XuEtAlFactoringCycleAgingCostBatteries2018}. Each battery starts the day with $50\%$ of its usable energy, filled from the shallowest segment upward, and returns to the same total energy at the end of the day. At $\Erate_b = 0$, all battery flows and wear costs are zero. The storage constraints are
\begin{align}
  e_{t+1,b,j} &= e_{t,b,j} + \tau\,\eta_{\mathrm{c}}\,\pch_{t,b,j} - \frac{\tau}{\eta_{\mathrm{d}}}\,\pdis_{t,b,j}, \qquad \forall t \in \cT,\ j \in \cJ, \label{eq:sys_soc} \\
  e_{1,b,j} &= \min\!\left(\bar{e}_{b,j},\ \left(\frac{1}{2}\Euse_b - \sum_{i=1}^{j-1} e_{1,b,i}\right)_{\!+}\right), \qquad \sum_{j \in \cJ} e_{T+1,b,j} = \frac{1}{2}\Euse_b, \label{eq:sys_wrap} \\
  0 \le \pch_{t,b} &\le P^{\mathsf{ch}}_{\mathsf{max},b}\,z_{t,b}, \qquad 0 \le \pdis_{t,b} \le P^{\mathsf{dis}}_{\mathsf{max},b}\,(1 - z_{t,b}), \label{eq:sys_excl} \\
  \pgrid_{t,b} &= \Pcomm_{t,b}\!\left(M_{t,b}, \Ptx_{t,b}\right) + \pch_{t,b} - \pdis_{t,b} \ge 0. \label{eq:sys_grid}
\end{align}

%=====================================================================%
\subsection{Wholesale electricity pricing and grid carbon accounting}\label{sec:sys_grid}
%=====================================================================%

Wholesale power market clearing and generator dispatch cause both the price and the carbon intensity of grid electricity to vary substantially across the day~\cite{OlsenKirschenProfitableEmissionsReducingEnergyStorage2020,ValenzuelaEtAlDynamicLocationalMarginalEmissions2024}. Let $\pi_{t,b} \in \mathbb{R}$ denote day-ahead nodal LMP in USD/kWh under a wholesale supply contract. Midday solar surpluses yield negative bids ($\pi_{t,b} < 0$) paying loads to absorb power, while evening gas peakers raise $\pi_{t,b}$ and emissions. Let $\mu_{t,b} \ge 0$ denote grid carbon intensity in kg\COtwo/kWh, via system-average intensity or marginal emission factors $\Delta \COtwo / \Delta \text{Load}$~\cite{HawkesEstimatingMarginalCO2EmissionsRates2010,SilerEvansEtAlMarginalEmissionsFactorsUSElectricity2012,ValenzuelaEtAlDynamicLocationalMarginalEmissions2024} (\secref{sec:res_stress}).

Signed carbon-adjusted electricity prices combine wholesale market charges with priced grid emissions and turn negative during severe midday renewable curtailment. With carbon price $\rho \ge 0$ in USD/t\COtwo{} applied to $\mu_{t,b}$~\cite{OlsenKirschenProfitableEmissionsReducingEnergyStorage2020}, factor $1/1000$ converting kg\COtwo{} to metric tons, and $\pitilde^+_{t,b} = (\pitilde_{t,b})_+$ and $\pitilde^-_{t,b} = (-\pitilde_{t,b})_+$, the effective electricity price in USD/kWh ($\pitilde_{t,b} < 0$ when $\pi_{t,b} < -(\rho/1000)\mu_{t,b}$) is
\begin{align}
  \pitilde_{t,b} = \pi_{t,b} + \frac{\rho}{1000}\,\mu_{t,b}.
  \label{eq:sys_price}
\end{align}
%%%%%%%%%%%%%%%%%%%%%%%%%%%%%%%%%%%%%%%%%%%%
\section{Problem formulation}\label{sec:problem}
%%%%%%%%%%%%%%%%%%%%%%%%%%%%%%%%%%%%%%%%%%%%

In this section, we outline a day-ahead joint wireless and battery scheduling formulation and construct a continuous-array benchmark. The variables include chain counts, bandwidths, PSDs, and battery flows. The relaxation replaces discrete chain counts by continuous values.

%=====================================================================%
\subsection{Joint radio and battery optimization}\label{sec:prob_joint}
%=====================================================================%

We formulate the coupled network schedule by summing carbon-adjusted grid import charges, piecewise-linear Rainflow discharge wear, and hardware chain-switching energy. Collecting all radio and storage decision variables over the horizon in $\Xi = (\bM, \bW, \bu, \mathbf{p}^{\mathsf{ch}}, \mathbf{p}^{\mathsf{dis}}, \mathbf{e}, \mathbf{z})$, the joint mixed-integer problem is
{\allowdisplaybreaks[1]
\begin{align}
  \min_{\Xi} \quad \Ctot(\Xi) &= \sum_{t \in \cT} \sum_{b \in \cB} \left[ \frac{\tau}{1000}\,\pitilde_{t,b}\,\pgrid_{t,b} + \tau \sum_{j \in \cJ} \cdeg_{b,j}\,\pdis_{t,b,j} \right] + \sum_{t=2}^{T} \sum_{b \in \cB} \frac{\betasw}{1000}\,\pitilde^+_{t,b}\,|M_{t,b} - M_{t-1,b}| \nonumber \\
  &\quad \text{s.t. } \eqref{eq:sys_bw},\ \eqref{eq:sys_rate},\ \eqref{eq:sys_pa_cap},\ \eqref{eq:sys_soc}\text{--}\eqref{eq:sys_grid},\ M_{t,b} \in \cM,\ z_{t,b} \in \{0,1\}.
  \label{eq:prob_joint}
\end{align}}

Problem~\eqref{eq:prob_joint} couples discrete multi-cell subarray selection and continuous subband power control across space with multi-segment battery state evolution and binary charge-discharge exclusivity across time. For a given installed battery capacity $\Erate_b$, the capital cost and the assumed calendar-aging charge remain fixed over the daily horizon. Objective~\eqref{eq:prob_joint} instead prices incremental cycle-depth wear and weights switching energy by $\pitilde^+_{t,b}$ so negative-price curtailment slots do not reward artificial antenna toggling. Switching energy enters the objective only, as we exclude it from $\pgrid_{t,b}$ and from the reported emissions.

Active chain muting saves linear PA bias power without battery wear at the cost of array gain, whereas battery shifting preserves array gain at the cost of conversion losses and cycle wear. Reducing $M_{t,b}$ saves $\Pchain(\Mmax-M_{t,b})$ in~\eqref{eq:sys_aau}, but reduces ZF gain, raises required RF power, and tightens the non-exporting discharge ceiling~\eqref{eq:sys_grid}. \secref{sec:proposed} resolves when radio and storage optimization separate and how muting changes required capacity.

%=====================================================================%
\subsection{Continuous-array relaxation}\label{sec:prob_relax}
%=====================================================================%

Discrete subarray states make the joint schedule a combinatorial multi-cell problem coupled across space by inter-cell interference and across time by battery state evolution. Relaxing the active chain counts from the discrete hardware set $\cMact$ to the continuous interval $[\Mmin, \Mmax]$~\cite{SenelEtAlJointTransmitCircuitPowerMinimization2019} while retaining the $J$-segment storage constraints~\eqref{eq:sys_soc}--\eqref{eq:sys_grid}~\cite{XuEtAlFactoringCycleAgingCostBatteries2018} defines the continuous-array relaxation. Let $\tilde{\Xi}$ denote any feasible schedule of that relaxation satisfying $M_{t,b} \in \{0\} \cup [\Mmin, \Mmax]$ for all $t \in \cT$ and $b \in \cB$. Because $\cMact \subseteq [\Mmin, \Mmax]$, the global minimum $\Clb$ of the relaxed problem lower-bounds every feasible discrete schedule:
\begin{align}
  \Clb = \min_{\tilde{\Xi}:\, M_{t,b} \in \{0\} \cup [\Mmin, \Mmax]} \ \Ctot(\tilde{\Xi}) \le \min_{\Xi:\, M_{t,b} \in \cM} \ \Ctot(\Xi).
  \label{eq:prob_lb}
\end{align}
%%%%%%%%%%%%%%%%%%%%%%%%%%%%%%%%%%%%%%%%%%%%
\section{Separation, sizing, and joint scheduling}\label{sec:proposed}
%%%%%%%%%%%%%%%%%%%%%%%%%%%%%%%%%%%%%%%%%%%%

In this section, we solve the joint radio-and-storage problem through a three-stage decomposition algorithm and specialize analytical rules for battery cycling and capacity sizing. \secref{sec:prop_sep} proves the separation result and gap bound. \secref{sec:prop_sizing} specializes cycling and sizing rules~\cite{XuEtAlFactoringCycleAgingCostBatteries2018,SenelEtAlJointTransmitCircuitPowerMinimization2019,PiovesanEtAlMachineLearningAnalyticalPowerConsumption2022}. \secref{sec:prop_alg} and \secref{sec:prop_comp} present CAMIMO and its complexity.

%=====================================================================%
\subsection{Two-stage separation scope and breakdown gap bound}\label{sec:prop_sep}
%=====================================================================%

Unidirectional cellular rectifiers couple slot-level antenna muting directly to horizon-wide battery dispatch. In a grid-exporting installation, site load and battery power enter the bill additively, making decoupled radio and battery optimization trivially exact. Under $\pgrid_{t,b} \ge 0$ in~\eqref{eq:sys_grid}, however, muting evening antennas lowers BS draw and restricts stored solar discharge. Let $\cR_t$ denote the feasible radio set of $(\bM_t, \bW_t, \bu_t)$ satisfying~\eqref{eq:sys_bw}, \eqref{eq:sys_rate}, and~\eqref{eq:sys_pa_cap} in slot $t \in \cT$. Replacing $\Pcomm_{t,b}$ in~\eqref{eq:sys_grid} with $q_{t,b}$ for $\mathbf{q}_b = (q_{1,b}, \dots, q_{T,b})^{\Trans} \in \mathbb{R}_+^T$, the single-site storage value function is
\begin{align}
  V_b(\mathbf{q}_b) = \min_{\mathbf{p}^{\mathsf{ch}}_b, \mathbf{p}^{\mathsf{dis}}_b, \mathbf{e}_b, \mathbf{z}_b} \sum_{t \in \cT} \left[ \frac{\tau}{1000}\,\pitilde_{t,b}\,(q_{t,b} + \pch_{t,b} - \pdis_{t,b}) + \tau \sum_{j \in \cJ} \cdeg_{b,j}\,\pdis_{t,b,j} \right] \quad \text{s.t. } \eqref{eq:sys_soc}\text{--}\eqref{eq:sys_grid}.
  \label{eq:prop_Vb}
\end{align}

Unlike wholesale storage arbitrage with unrestricted grid export~\cite{XuEtAlFactoringCycleAgingCostBatteries2018,WangEtAlTwoScaleStochasticControlIntegrated2018}, the non-exporting rectifier ceiling shrinks the feasible battery discharge set whenever antenna muting reduces evening radio power. Let $\Pcommts_{t,b}$ and $\Mts_{t,b}$ denote the site powers and chain counts from minimizing $\sum_{b \in \cB} \Pcomm_{t,b}$ at $R_{t,\ell} = D_{t,\ell}$ in each slot $t$ before solving~\eqref{eq:prop_Vb}, giving two-stage cost $\Cts$ versus global optimum $C^\star$ of~\eqref{eq:prob_joint}. Let $\bar{\pitilde}^-_b = (\max_{t' \in \cT} \pitilde^-_{t',b}) / (\eta_{\mathrm{c}}\eta_{\mathrm{d}})$, let $\Pcommhi_{t,b} = \Pfix(\Mmax) + \Pchain\Mmax + \lamPA\Pbsmax$ denote maximum site power, and let $\Pcommlo_{t,b}$ denote minimum single-cell power over $(M_{t,b}, W_{t,b,s}, u_{t,b,\ell})$ after removing inter-cell and residual intra-cell interference. The absorption headroom and multi-cell slack are
\begin{align}
  \DPabs_{t,b} &= \Pcommhi_{t,b} - \Pcommts_{t,b} \ge 0, \qquad
  \DPmc_{t,b}   = \Pcommts_{t,b} - \Pcommlo_{t,b} \ge 0.
  \label{eq:prop_abs}
\end{align}

\begin{proposition}[Separation scope and decomposition gap bound]\label{prop:separation}
Suppose $\cR_t \ne \emptyset\ \forall t \in \cT$.
\begin{enumerate}
  \item[(i)] If $\betasw = 0$, $\pitilde_{t,b} \ge 0$ for all $(t,b)$, and decoupled cell feasible power sets make $(\min \Pcomm_{t,1}, \dots, \min \Pcomm_{t,B})^{\Trans}$ achievable in $\cR_t$, then $V_b(\mathbf{q}_b)$ is componentwise nondecreasing on $\mathbb{R}_+^T$ and two-stage scheduling is globally optimal ($\Cts = C^\star$).
  \item[(ii)] For signed effective prices $\pitilde_{t,b} \in \mathbb{R}$, over-provisioning cap $\epscap \ge 0$, switching energy $\betasw \ge 0$, and multi-cell interference coupling, the optimality gap $\Delta C = \Cts - C^\star$ satisfies
  \begin{align}
    0 \le \Delta C &\le \overline{\Delta C} = \sum_{t \in \cT} \sum_{b \in \cB} \frac{\tau}{1000}\,\bar{\pitilde}^-_b\,\DPabs_{t,b} + \sum_{t=2}^{T} \sum_{b \in \cB} \frac{\betasw}{1000}\,\pitilde^+_{t,b}\,|\Mts_{t,b} - \Mts_{t-1,b}| \nonumber \\
    &\quad + \sum_{t \in \cT} \sum_{b \in \cB} \frac{\tau}{1000}\,\pitilde^+_{t,b}\,\DPmc_{t,b}.
    \label{eq:prop_gap}
  \end{align}
\end{enumerate}
\end{proposition}

The proof of Proposition~\ref{prop:separation} uses a construction that we call charge-discharge pruning. Given any feasible schedule, we remove the discharge that exceeds the Stage~1 site power together with a matching amount of charging, thus obtaining a pruned battery schedule that is feasible at the Stage~1 site power and has no higher wear (Appendix). Keeping extra evening chains active solely to discharge more battery energy requires $1/(\eta_{\mathrm{c}}\eta_{\mathrm{d}}) \ge 1$ units of earlier charging plus positive Rainflow wear per unit of extra load, which cannot lower cost when all $\pitilde_{t',b} \ge 0$. Conversely, when curtailment makes $\pitilde_{t',b} < 0$, a site that absorbs the headroom $\DPabs_{t,b}$ is paid for up to $\DPabs_{t,b} / (\eta_{\mathrm{c}}\eta_{\mathrm{d}})$ units of extra charging, which gives the first term in~\eqref{eq:prop_gap}. Because $\bar{\pitilde}^-_b$ bounds round-trip charging without C-rate clipping, and since~\eqref{eq:prop_gap} holds for any feasible Stage~1 schedule, including Gauss--Seidel descent on coupled slots, $\overline{\Delta C}$ is a conservative certificate computed from the Stage~1 schedule.

%=====================================================================%
\subsection{Cycling depth threshold and battery-sizing design rule}\label{sec:prop_sizing}
%=====================================================================%

Closed-form benchmarks for daily battery cycling depth and array-scaled storage sizing follow from continuous-segment Rainflow wear and single-cell ZF antenna optimization~\cite{XuEtAlFactoringCycleAgingCostBatteries2018,SenelEtAlJointTransmitCircuitPowerMinimization2019,PiovesanEtAlMachineLearningAnalyticalPowerConsumption2022}. Consider a single BS (suppressing subscript $b$ on single-site prices and capacities) in slot $t$ under perfect intra-cell CSI ($\vartheta_{b,\ell} = 1$), uniform rank $K_{t,b,s} = K < \Mmin$, and fixed bandwidths $W_{t,b,s}$ and co-channel interference $I_{t,\ell}$ independent of $\Mmax$. Under the continuous chain relaxation $M_{t,b} \in [\Mmin, \Mmax]$ and nonnegative prices $\min_{t \in \cT} \pitilde_t \ge 0$, we define the normalized RF load $\Psi_{t,b}$, relaxed BS power $\Pcomm_{t,b}(M_{t,b})$, and single-cycle net spread $\Dpinet(\rho)$ as
\begin{align}
  \Psi_{t,b} &= \sum_{s \in \cS_{t,b}} W_{t,b,s} \sum_{\ell \in \cL_{t,b,s}} \frac{\left(2^{D_{t,\ell}/W_{t,b,s}} - 1\right)\left(\No + I_{t,\ell}\right)}{g_{b,\ell}} > 0, \label{eq:prop_psi} \\
  \Pcomm_{t,b}(M_{t,b}) &= \Pfix(\Mmax) + \Pchain M_{t,b} + \frac{\lamPA \Psi_{t,b}}{M_{t,b} - K}, \label{eq:prop_pcomm} \\
  \Dpinet(\rho) &= \max_{t \in \cT} \eta_{\mathrm{d}} \pitilde_t - \min_{t \in \cT} \frac{\pitilde_t}{\eta_{\mathrm{c}}}. \label{eq:prop_dnet}
\end{align}

\begin{proposition}[Cycling depth threshold and battery-sizing slope]\label{prop:sizing}
Under power-law Rainflow wear $\Phi(\delta) = \kappa_{\mathsf{chem}} \delta^{\beta_{\mathsf{chem}}}$ ($\kappa_{\mathsf{chem}} > 0, \beta_{\mathsf{chem}} > 1$) in the continuous-segment limit $J \to \infty$~\cite{XuEtAlFactoringCycleAgingCostBatteries2018} and the AAU power split~\eqref{eq:sys_aau}~\cite{SenelEtAlJointTransmitCircuitPowerMinimization2019,PiovesanEtAlMachineLearningAnalyticalPowerConsumption2022} with perfect intra-cell CSI ($\vartheta_{b,\ell} = 1$) and continuous chain relaxation $M_{t,b} \in [\Mmin, \Mmax]$:
\begin{enumerate}
  \item[(i)] For an isolated cycle with nonnegative prices, the minimum-price charging interval preceding the maximum-price discharge, freely chosen initial and final energy at the lower turning point, and non-binding C-rate and non-export bounds, no discharge occurs ($\delta^\star = 0$) when $\Dpinet(\rho) \le 0$, whereas for $\Dpinet(\rho) > 0$ the optimal cycle depth is
  \begin{align}
    \delta^\star(\rho, c_{\mathsf{pack}}, \kappa_{\mathsf{chem}}) = \min\!\left(1 - \thetar,\ \left[\frac{\Dpinet(\rho)}{c_{\mathsf{pack}}\,\kappa_{\mathsf{chem}}\,\beta_{\mathsf{chem}}}\right]^{\frac{1}{\beta_{\mathsf{chem}} - 1}}\right).
    \label{eq:prop_delta}
  \end{align}
  \item[(ii)] Whenever the unconstrained ZF minimizer $M^\dagger_{t,b} = K + \sqrt{\lamPA \Psi_{t,b} / \Pchain}$~\cite{SenelEtAlJointTransmitCircuitPowerMinimization2019} is in $[\Mmin, \Mmax]$ and satisfies $\Ptx_{t,b}(M^\dagger_{t,b}) \le \Ppamax M^\dagger_{t,b}$, chain muting cuts BS power over always-on operation by $(\sqrt{\Pchain(\Mmax - K)} - \sqrt{\lamPA\Psi_{t,b}/(\Mmax - K)})^2 \ge 0$. Suppose uniform rank $K < \Mmin$, subband bandwidths, and co-channel interference are fixed, and $M^\dagger_{t,b} \in [\Mmin, \Mmax)$ lies in the strict interior muting regime for all $t \in \cT_{\mathsf{dirty}} \subseteq \cT$ of duration $H_{\mathsf{dirty}} = \tau |\cT_{\mathsf{dirty}}| > 0$. To displace fraction $\theta_{\mathsf{shift}} \in (0,1]$ of load over $\cT_{\mathsf{dirty}}$ at depth $\delta^\star > 0$, required rated storage $\Erate_{\mathsf{mute}}(\Mmax)$ and $\Erate_{\mathsf{on}}(\Mmax)$ satisfy
  \begin{align}
    \frac{\partial \Erate_{\mathsf{mute}}(\Mmax)}{\partial \Mmax} &= \frac{\theta_{\mathsf{shift}}\,H_{\mathsf{dirty}}}{\eta_{\mathrm{d}}\,\delta^\star}\,\Ptran < \frac{\theta_{\mathsf{shift}}}{\eta_{\mathrm{d}}\,\delta^\star} \sum_{t \in \cT_{\mathsf{dirty}}} \tau \!\left(\Ptran + \Pchain - \frac{\lamPA\,\Psi_{t,b}}{(\Mmax - K)^2}\right) \nonumber \\
    &= \frac{\partial \Erate_{\mathsf{on}}(\Mmax)}{\partial \Mmax}.
    \label{eq:prop_slope}
  \end{align}
\end{enumerate}
\end{proposition}

Single-cycle marginal wear balance explains when battery cycling stays shallow and why muting reduces storage growth across large arrays. Part~(i) maximizes $(\Dpinet(\rho)\delta - c_{\mathsf{pack}}\Phi(\delta))(\Erate / 1000)$ over internal-energy depth $\delta \in [0, 1 - \thetar]$~\cite{XuEtAlFactoringCycleAgingCostBatteries2018}, showing that narrow spreads $\Dpinet(\rho)$ or high wear $c_{\mathsf{pack}}\kappa_{\mathsf{chem}}$ keep $\delta^\star$ small. Under the fixed boundary energy in~\eqref{eq:sys_wrap}, the chronological order of price extrema can further limit attainable depth. Thus,~\eqref{eq:prop_delta} is an unconstrained benchmark for the daily schedule. Part~(ii) differentiates $\Erate(\Mmax) = (\theta_{\mathsf{shift}}/(\eta_{\mathrm{d}}\delta^\star))\sum_{t \in \cT_{\mathsf{dirty}}} \tau \Pcomm_{t,b}(\Mmax)$ via Theorem~2 in~\cite{SenelEtAlJointTransmitCircuitPowerMinimization2019} with $\Pfix(\Mmax) = P_0 + P_{\mathsf{BB}} + \Ptran\Mmax$~\cite{PiovesanEtAlMachineLearningAnalyticalPowerConsumption2022}: $\Pcomm_{t,b}(M^\dagger_{t,b}) = \Pfix(\Mmax) + \Pchain K + 2\sqrt{\Pchain\lamPA\Psi_{t,b}}$ eliminates $\Pchain$ ($74.9\%$ of per-chain static draw without PA idle mode) from marginal storage growth. The slope $\Ptran$ also holds in slots with $M^\dagger_{t,b} < \Mmin$, where the BS operates at $\Mmin$ within the PA limit and the active chain count again does not vary with $\Mmax$.

%=====================================================================%
\subsection{Three-stage scheduling algorithm}\label{sec:prop_alg}
%=====================================================================%

Three-stage scheduling combines per-slot Gauss--Seidel chain muting, per-site linear or mixed-integer battery dispatch, and conditional shadow-price refinement on coupled slots. In Algorithm~\ref{alg:camimo}, Stage~1 minimizes $\sum_{b \in \cB} \Pcomm_{t,b}$ at $R_{t,\ell} = D_{t,\ell}$ per slot via coordinate descent over $M_{t,b} \in \cM$, alternating M-matrix power inversion~\cite{SenelEtAlJointTransmitCircuitPowerMinimization2019} with damped-Newton subband allocation. Stage~2 solves~\eqref{eq:prop_Vb} at each BS first as an LP, invoking branch-and-bound on $z_{t,b}$ only if charge-discharge overlap arises when $\cT_{-,b} = \{t \in \cT : \pitilde_{t,b} \le 0\} \ne \emptyset$ (branching first on $\cT_{-,b}$ and on remaining slots if needed)~\cite{LiEtAlStorageLikeDevicesLoadLeveling2015}. Fixing $z_{t,b}$ yields non-export dual $\nu^{\mathsf{exp}}_{t,b} \ge 0$ of $\pgrid_{t,b} \ge 0$ in~\eqref{eq:sys_grid} and marginal load weight $w^{\mathsf{sh}}_{t,b} = (\tau/1000)\pitilde_{t,b} - \nu^{\mathsf{exp}}_{t,b}$ (\secref{sec:disc_oran}). Stage~3 runs when $\min_{t,b} w^{\mathsf{sh}}_{t,b} < 0$ with $\epscap > 0$, when $\betasw > 0$, or on asymmetric slots defined with tolerance $\varepsilon_{\mathsf{tol}} = 10^{-9}$ by
\begin{align}
  \frac{\max_{b \in \cB} \max\!\left(w^{\mathsf{sh}}_{t,b}, \varepsilon_{\mathsf{tol}}\right)}{\min_{b \in \cB} \max\!\left(w^{\mathsf{sh}}_{t,b}, \varepsilon_{\mathsf{tol}}\right)} > 1.01.
  \label{eq:prop_asym}
\end{align}

Conditional Stage~3 refinement updates the radio schedule only when the coupled objective $\Ctot$ decreases while maintaining all wireless rate and power constraints. On asymmetric slots~\eqref{eq:prop_asym}, Stage~3 re-solves weighted chain selection with weights $\max(w^{\mathsf{sh}}_{t,b},\varepsilon_{\mathsf{tol}})$. Negative-shadow-price absorption solves a joint PSD LP at fixed bandwidths and chains, enforcing both SINR limits in~\eqref{eq:sys_rate} and every PA budget; at $\epscap=\infty$, Stage~3 first proposes $M_{t,b}=\Mmax$ for negative-weight active cells. When $\betasw > 0$, per-BS Viterbi dynamic programming proposes chain states including empty-cell sleep and their transition costs. A full multi-cell power and bandwidth solve follows those state changes. Independently recomputed rates, bandwidths, and powers must satisfy all constraints before battery dispatch is re-solved and a lower $\Ctot$ is accepted.

\begin{algorithm}[t]
\caption{Three-stage carbon- and aging-aware massive MIMO and storage scheduler (CAMIMO)}
\label{alg:camimo}
{\small\linespread{1.15}\selectfont
\begin{algorithmic}[1]
\REQUIRE Horizon $\cT$, cells $\cB$, demands $\{D_{t,\ell}\}$, grid signals $\{\pi_{t,b}, \mu_{t,b}\}$, carbon price $\rho$, states $\cM$, wear costs $\{\cdeg_{b,j}\}$.
\ENSURE Radio schedule $(\bM, \bW, \bu)$, battery dispatch $(\mathbf{p}^{\mathsf{ch}}, \mathbf{p}^{\mathsf{dis}}, \mathbf{e})$, gap bound $\overline{\Delta C}$.
\FOR{$t = 1$ \TO $T$}
  \STATE Set $M_{t,b} \leftarrow 0$ on empty cells ($N_{t,b} = 0$) and initialize $M_{t,b} \leftarrow \Mmax$ otherwise.
  \STATE Alternate M-matrix transmit power inversion and Newton subband allocation with Gauss--Seidel updates of $M_{t,b} \in \cMact$ to obtain $(\bMts_t, \bWts_t, \buts_t)$ and $\Pcommts_{t,b}$.
\ENDFOR
\FOR{$b = 1$ \TO $B$}
  \STATE Solve the LP relaxation of~\eqref{eq:prop_Vb} at $\mathbf{q}_b = \bPcommts_b = (\Pcommts_{1,b}, \dots, \Pcommts_{T,b})^{\Trans}$; if $\min(\pch_{t,b}, \pdis_{t,b}) > 0$ for any $t$, enforce $z_{t,b} \in \{0,1\}$ via branch-and-bound.
  \STATE Extract non-export duals $\nu^{\mathsf{exp}}_{t,b}$ and set $w^{\mathsf{sh}}_{t,b} \leftarrow (\tau/1000)\pitilde_{t,b} - \nu^{\mathsf{exp}}_{t,b}$.
\ENDFOR
\STATE Compute the decomposition gap bound $\overline{\Delta C}$ from~\eqref{eq:prop_gap}.
\IF{$\min_{t,b} w^{\mathsf{sh}}_{t,b} < 0$ with $\epscap > 0$, or $\betasw > 0$, or~\eqref{eq:prop_asym} holds for any $t \in \cT$}
  \STATE Re-solve weighted slot chain selection on asymmetric slots, apply negative-shadow-price power absorption, and run per-BS Viterbi smoothing followed by a full radio solve when $\betasw > 0$.
  \STATE Check radio feasibility, re-solve~\eqref{eq:prop_Vb} per BS $b \in \cB$, and keep the schedule ($\Ccam$) if $\Ctot$ drops.
\ENDIF
\end{algorithmic}}
\end{algorithm}

%=====================================================================%
\subsection{Computational complexity}\label{sec:prop_comp}
%=====================================================================%

Each stage of CAMIMO has polynomial complexity on positive-price days, as Stage~1 searches a finite set of subarray states and Stage~2 decomposes into one LP per site. In Stage~1, each slot runs $I_{\mathsf{init}} = 18$ damped-Newton bandwidth and M-matrix power-inversion steps at $\Mmax$, followed by $I_{\mathsf{GS}}$ Gauss--Seidel sweeps testing $|\cMact|$ chain states per BS and $I_{\mathsf{warm}} = 8$ bandwidth re-centering steps; with $N_t = \sum_{b \in \cB} N_{t,b}$ active zones and $\Nmax = \max_{t \in \cT} N_t$, Stage~1 takes $\mathcal{O}(T (I_{\mathsf{init}} + I_{\mathsf{GS}}(B|\cMact| + I_{\mathsf{warm}})) \Nmax^3)$ operations. Because site batteries share no DC bus, Stage~2 solves $B$ single-site LPs of size $\mathcal{O}(TJ)$ in $\mathcal{O}(B \cdot \mathrm{poly}(TJ))$ time whenever $\cT_{-,b} = \emptyset$~\cite{XuEtAlFactoringCycleAgingCostBatteries2018,LiEtAlStorageLikeDevicesLoadLeveling2015}. Branching only on $\cT_{-,b}$ takes at most $2^{|\cT_{-,b}|}$ LPs, or up to $2^T$ if other slots branch. On our 20-day CAISO benchmark, the LP relaxation is integer-feasible or closes at the root node on every site-day. Stage~3 Viterbi smoothing adds $\mathcal{O}(B T |\cMact|^2)$ operations when $\betasw > 0$.
%%%%%%%%%%%%%%%%%%%%%%%%%%%%%%%%%%%%%%%%%%%%
\section{Numerical results}\label{sec:results}
%%%%%%%%%%%%%%%%%%%%%%%%%%%%%%%%%%%%%%%%%%%%

Numerical experiments on a 7-cell 64-chain urban macro cluster driven by four-season California grid prices and carbon intensities evaluate CAMIMO against five baselines and the continuous-array relaxation benchmark. We define the baselines and metrics before evaluating seasonal operation, chemistry and sizing effects, reserves, computational scaling, and stress tests.

%=====================================================================%
\subsection{Simulation setup and benchmark baselines}\label{sec:res_setup}
%=====================================================================%

\tabref{tab:sim_params} lists the nominal urban macro (UMa) non-line-of-sight (NLOS) and outdoor-to-indoor (O2I) propagation~\cite{3GPPStudyChannelModelFrequencies2022}, inter-site distance (ISD), space-division multiple-access (SDMA), 64T64R AAU~\cite{PiovesanEtAlMachineLearningAnalyticalPowerConsumption2022,PeschieraEtAlOptimizingTimeSpacePowerDomain2026}, and LFP and NMC Rainflow parameters~\cite{XuEtAlFactoringCycleAgingCostBatteries2018}. A $1.5 \times 1.5$~km region has $L = 144$ square $125$~m zones at $3.5$~GHz over 15-minute slots ($\tau = 0.25$~h, $T = 95$ slots, $23.75$~h). Zone-center gains $g_{b',\ell}$ follow 3GPP TR~38.901 UMa NLOS median path loss ($25$~m BS, $1.5$~m user, $0$~dBi element, zero shadowing) plus $20$~dB O2I loss~\cite{3GPPStudyChannelModelFrequencies2022}, $\mathrm{PL}(d) = 44.4 + 39.08\log_{10}(d)$~dB ($d \ge 1$~m). We use 20 day-ahead LMP~\cite{CAISOOpenAccessSameTimeInformation2026} and system-average hourly carbon-intensity~\cite{CAISOEmissions2026} profiles from 2026 at the California Independent System Operator (CAISO) SP15 hub (\texttt{TH\_SP15\_GEN-APND}) on days~3, 9, 15, 21, and~27 of January, April, August, and October using the August~20, 2025 current-auction settlement price $\rho = 28.76$~USD/t\COtwo~\cite{CARBAugustJointAuctionProceeds2025} (7-BS cluster totals unless noted per BS). Five seeds drive the 600-agent mobility generator of~\cite{ParkChaeEnergyEfficiencyOptimizationDistributedMIMO2026} extending MATSim~\cite{MATSimBook2016} (four classes in ratio 12:8:5:5 sampled every $10$~s) at $400$~GB/month per agent ($738.7$~Mbps cluster mean, $1.06$~bit/s/Hz per BS, midday peak $1.63\times$ mean) across $100$ instances. The $550.23$~W full-array fixed floor, $341.57/64$~W chain bias, and $200/64$~W RF ceiling follow Table~II of~\cite{PeschieraEtAlOptimizingTimeSpacePowerDomain2026}. For scenario calibration, we assume the split $P_0+P_{\mathsf{BB}}=435.5$~W, $\Ptran=(550.23-435.5)/64$~W, sleep draw $435.5$~W, and affine slope $\lamPA=1/0.38$.

Five operational baselines isolate antenna and storage control. Static B0 keeps all $64$ chains active with no storage. Bill-only B1 keeps all chains active and schedules $15$~kWh/BS storage without carbon or wear charges, evaluated ex post with both. Storage-only B2 keeps all chains active and prices carbon and wear. Muting-only B3 selects $M_{t,b}\in\{0,8,16,32,64\}$ without storage. Binary-sleep B4 combines $15$~kWh/BS storage with $M_{t,b}=0$ on empty cells and $64$ otherwise~\cite{MaEtAlOptimalConfigurationBaseStationEnergy2022}. All methods share the bandwidth and power solver and include the same switching charge. With the packs treated as already installed, operating gains exclude the assumed calendar charge. Continuous-array reference $\Crel$ (Cont.\ Relax.) alternates chain bisection on $[8,64]$, power inversion, battery dispatch, and two shadow-price passes. It matches the analytical single-cell, single-subband limit but supplies no global optimality certificate for the coupled cluster.

For operating costs and paired gains, we replace the segmented wear in~\eqref{eq:prob_joint} with ex-post four-point Rainflow wear~\cite{AmzallagEtAlStandardizationRainflowCountingMethodFatigue1994}. We report 95\% Student-$t$ intervals over day means, averaging seeds within each day. Gains use paired day differences. Separation gains and bounds retain the segmented objective~\eqref{eq:prob_joint}. The intervals describe variation across the selected days. Across 100 instances, in-solver wear averages $\$0.464$/day versus $\$0.461$/day ex post, with mean absolute difference $\$0.0028$/day. Estimated pack life is $1/(f_{\mathsf{cal}}+365\bar{f}_{\mathsf{cyc}})$, where $\bar{f}_{\mathsf{cyc}}$ is daily cycle life loss and assumed $f_{\mathsf{cal}}=0.05\text{ yr}^{-1}$ (LFP) or $0.10\text{ yr}^{-1}$ (NMC). Both losses are normalized to the $80\%$ retained-capacity endpoint, giving calendar-only lifetimes of $20$ and $10$ years.

\begin{table}[t]
\centering
\caption{Nominal 7-cell 64T64R massive MIMO and storage evaluation parameters.}
\label{tab:sim_params}
{\footnotesize
\setlength{\tabcolsep}{3.1pt}
\begin{tabular}{lll}
\hline
Parameter & Symbol & Nominal value \\
\hline
Cluster cells, ISD, zones & $B$, ISD, $L$ & $7$ hex cells, $500$~m, $144$ ($125$~m) zones \\
Carrier, bandwidth, noise PSD & $\fc$, $\Wtot$, $\No$ & $3.5$~GHz, $100$~MHz, $3.2\times 10^{-20}$~W/Hz \\
UMa NLOS + O2I path loss & $\mathrm{PL}(d)$ & $44.4 + 39.08\log_{10}(d)$~dB ($d \ge 1$~m)~\cite{3GPPStudyChannelModelFrequencies2022}, $\vartheta_{b,\ell} = 1$ \\
Subarray set, SDMA, sweeps & $\cM$, $\Kmax$, $I_{\mathsf{GS}}$ & $\{0, 8, 16, 32, 64\}$, $4$ zones/subband, $2$ sweeps ($\epscap = 0.05$) \\
AAU static, sleep, chain draw & $P_0 + P_{\mathsf{BB}}$, $\Psleep$, $\Ptran$, $\Pchain$ & $435.5$~W, $435.5$~W, $1.79$~W, $5.34$~W \\
PA slope, per-chain RF cap & $\lamPA$, $\Ppamax$ & $2.63$, $3.125$~W/chain ($\Pbsmax = 3.125\Mmax$) \\
Capacity, reserve, C-rate & $\Erate_b$, $\thetar$, $\gamma_{\mathrm{C}}$ & $15$~kWh, $0.20$, $0.5\text{ h}^{-1}$ ($\eta_{\mathrm{c}} = \eta_{\mathrm{d}} = 0.92$, $J = 16$) \\
Cycle aging & $\beta_{\mathsf{chem}}$, $\kappa_{\mathsf{chem}}$ & $2.03$, $2.62\times 10^{-4}$ (LFP) and $5.24\times 10^{-4}$ (NMC) \\
Calendar life loss, carbon price & $f_{\mathsf{cal}}$, $\rho$ & $0.05\text{ yr}^{-1}$ (LFP) and $0.10\text{ yr}^{-1}$ (NMC), $28.76$~USD/t\COtwo \\
\hline
\end{tabular}}
\end{table}

%=====================================================================%
\subsection{Seasonal benchmark and diurnal dispatch regimes}\label{sec:res_seasonal}
%=====================================================================%

Across the 100-instance four-season benchmark at $1.06$~bit/s/Hz mean cell load, CAMIMO matches the continuous-array relaxed reference within $0.34\%$ and has lower mean operating cost and emissions than every baseline. With $15$~kWh LFP packs ($135$~USD/kWh) at $\rho=28.76$~USD/t\COtwo, CAMIMO achieves $\$2.95\pm1.18$/day and $15.50\pm3.68$~kg\COtwo/day versus $\$2.94\pm1.17$/day for $\Crel$. Paired savings over B2 are $\$1.96\pm0.53$/day ($39.8\%$) and $9.39\pm1.78$~kg\COtwo/day ($37.7\%$). Savings over B3 are $\$1.08\pm0.29$/day ($26.7\%$) and $3.94\pm1.42$~kg\COtwo/day ($20.3\%$). Gains over B4 are $\$1.13\pm0.34$/day and $5.50\pm1.06$~kg\COtwo/day. Estimated LFP life rises from $12.8$ years for B1 and $14.7$ for B2 to $16.3$ years. CAMIMO imports $107.06$~kWh/day versus B3's $98.54$~kWh/day: conversion losses raise energy use by $8.6\%$, while shifting import to cleaner hours reduces emissions.

\begin{figure}[t]
\centering
\includegraphics[width=0.95\columnwidth]{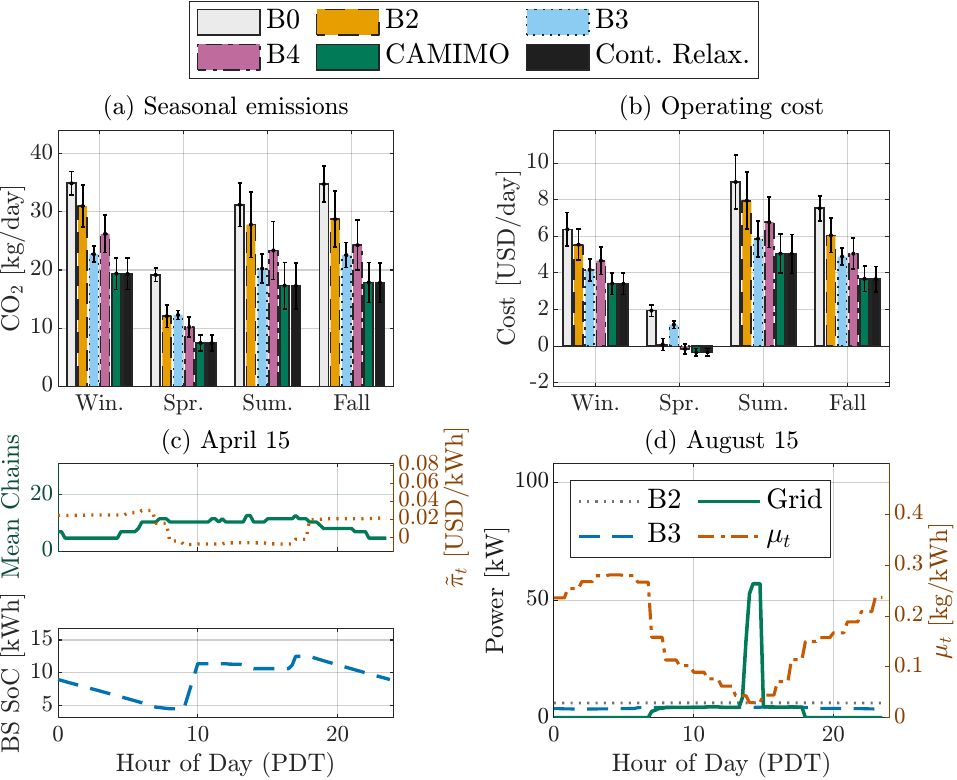}
\caption{Seasonal emissions and operating cost in panels~(a)--(b) for $15$~kWh/BS LFP at $135$~USD/kWh and $\rho=28.76$~USD/t\COtwo. Bars show 100-instance means and day-level standard errors. Panel~(c) plots Apr.~15 mean chains, effective price, and BS SoC. Panel~(d) plots Aug.~15 cluster loads, grid import, and carbon intensity at $\rho=100$~USD/t\COtwo{} as midday charging displaces evening import.}
\label{fig:seasonal}
\end{figure}

Seasonal grid dynamics reverse the cost ordering of storage-only B2 and muting-only B3 between spring curtailment and the other seasons, while CAMIMO has the lowest seasonal means. In spring, B2 costs $\$0.10$/day versus B3's $\$1.18$/day. CAMIMO reaches $-\$0.34\pm0.59$/day and $7.47\pm3.88$~kg\COtwo/day (\figref{fig:seasonal}(a)--(b)). On Apr.~15, CAMIMO uses $4.6$--$12.6$ mean chains/BS (\figref{fig:seasonal}(c)). Midday import hits $57$~kW and eliminates Aug.~15 evening import (\figref{fig:seasonal}(d)).

%=====================================================================%
\subsection{Carbon-price and battery-chemistry substitution}\label{sec:res_chem}
%=====================================================================%

Antenna muting reduces emissions with little battery cycling when the daily carbon-adjusted price spread is small and complements deeper cycling across LFP and NMC packs as carbon prices rise. Across 20 CAISO days (seed~4) and $\rho \in \{0,\allowbreak 28.76,\allowbreak 100,\allowbreak 150,\allowbreak 200,\allowbreak 300,\allowbreak 1000\}$~USD/t\COtwo{} with $15$~kWh/BS LFP ($135$~USD/kWh) and NMC ($135$ and $300$~USD/kWh) packs, NMC at $300$~USD/kWh and $\rho = 0$ limits mean daily maximum depth to $10.0\%$ (near $\delta^\star = 12.0\%$ in Proposition~\ref{prop:sizing}(i)) yet cuts \COtwo{} from $28.91$ (B2) to $18.39$~kg/day via muting, reaching $18.2\%$ depth ($\delta^\star = 21.6\%$) and $15.23$~kg/day at $\rho = 300$~USD/t\COtwo. Under narrow spreads $\Dpinet(\rho)$, Proposition~\ref{prop:sizing}(i) predicts shallow cycling, with chain muting yielding most savings.

\begin{figure}[t]
\centering
\includegraphics[width=0.95\columnwidth]{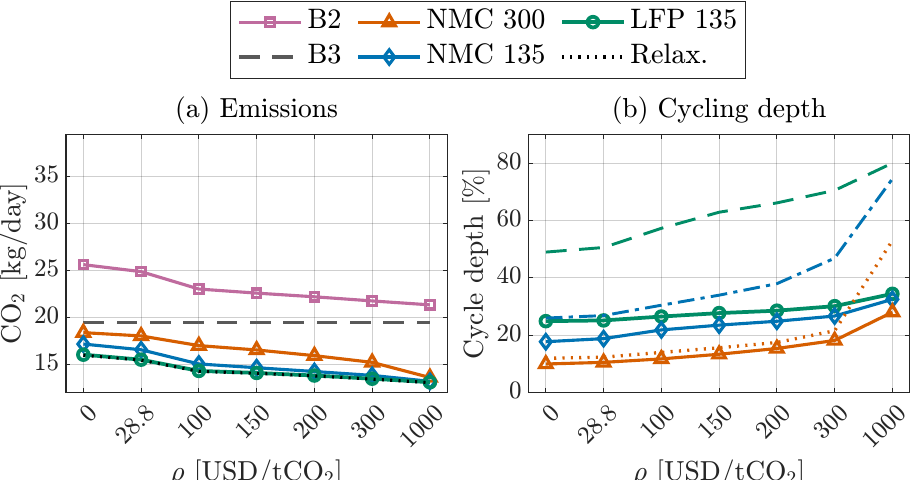}
\caption{Mean daily cluster emissions and maximum cycle depth versus carbon price for $15$~kWh/BS packs over 20 CAISO days. Colored curves denote CAMIMO. Legend prices are USD/kWh. B2 and Cont.\ Relax. use LFP. CAMIMO emits less than B2 and B3 across the tested chemistries. In panel~(b), solid curves show scheduled depths and dashed curves show the unconstrained single-cycle benchmark~\eqref{eq:prop_delta}, with colors identifying chemistry. Carbon-price categories are equally spaced.}
\label{fig:chem_rho}
\end{figure}

Lower-wear LFP packs cycle deeper than high-wear NMC packs. Mean scheduled depths remain below the unconstrained single-cycle benchmark at every tested carbon price. From $\rho=0$ to $1000$~USD/t\COtwo, LFP ($135$~USD/kWh) reaches $24.9\%$--$34.4\%$ mean daily maximum depth, emits $16.05$--$13.12$~kg/day, and has estimated life of $16.5$--$14.8$ years. At $\rho=1000$~USD/t\COtwo, the benchmark reaches $80\%$ for LFP and $75\%$/$53\%$ for NMC at $135$/$300$~USD/kWh (\figref{fig:chem_rho}(b)). Its dashed curves use daily price extrema, including signed-price cases outside Proposition~\ref{prop:sizing}(i). Fixed boundary energy, price ordering, and the non-exporting ceiling $\pdis_{t,b}\le\Pcomm_{t,b}$ ($\approx0.65$~kW/BS in the evening) constrain the implemented schedule.

%=====================================================================%
\subsection{Emissions scaling across battery capacities and array dimensions}\label{sec:res_sizing}
%=====================================================================%

Active chain muting slows the growth of daily emissions across feasible 32- to 128-chain arrays at fixed battery capacity. We sweep $\Erate_b\in\{0,5,10,15,20,30\}$~kWh/BS and $\Mmax\in\{32,64,128\}$ over 20 CAISO days (seed~4, $\rho=100$~USD/t\COtwo), holding $P_0+P_{\mathsf{BB}}=435.5$~W and $\Pbsmax=3.125\Mmax$~W. At $\Mmax=64$, muting without storage averages $19.47$~kg\COtwo/day and $\$5.42$/day, below B2 with $30$~kWh/BS ($21.40$~kg/day, $\$5.90$/day). At $\Mmax=128$, CAMIMO with $10$~kWh/BS averages $17.76$~kg/day and $\$5.04$/day versus $33.01$~kg/day and $\$9.43$/day for B2 with $30$~kWh/BS: reductions of $46.2\%$ and $46.6\%$. The smaller pack also avoids an assumed calendar life-loss charge of $\$0.37$/day per BS.

\begin{figure}[t]
\centering
\includegraphics[width=0.95\columnwidth]{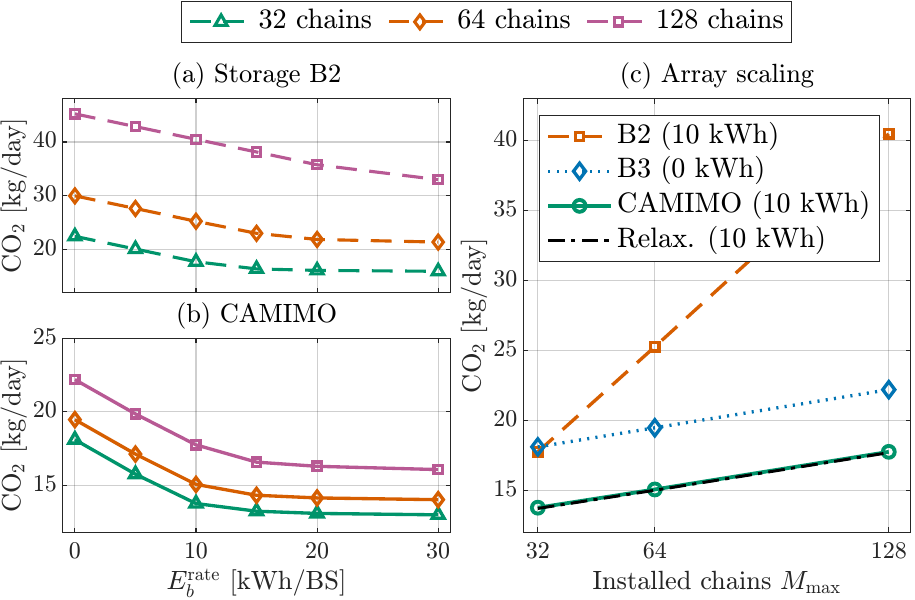}
\caption{Mean daily cluster emissions versus rated battery capacity and installed chains at $\rho=100$~USD/t\COtwo{} (LFP, $135$~USD/kWh). Panels~(a)--(b) compare B2 and CAMIMO across feasible arrays. Panel~(c) compares array-size trends with B3 and Cont.\ Relax. The 16-chain case is omitted because two slots require over the $50$~W PA limit even without interference.}
\label{fig:sizing}
\end{figure}

Chain muting slows the growth of emissions with array size, while its storage-sizing gain persists when PA micro-sleep lowers the per-chain idle draw. Quadrupling $\Mmax$ from $32$ to $128$ at $\Erate_b=10$~kWh raises B2 emissions from $17.75$ to $40.50$~kg\COtwo/day, whereas CAMIMO rises $29.0\%$, from $13.76$ to $17.76$~kg/day (\figref{fig:sizing}). Muting removes active PA bias from the marginal sizing slope but retains passive transceiver draw~\eqref{eq:prop_slope}. With TDD PA micro-sleep ($\Pchain=2.53$~W)~\cite{PeschieraEtAlOptimizingTimeSpacePowerDomain2026}, $64$-chain CAMIMO with $5$~kWh/BS emits $16.32$~kg/day versus $17.05$~kg/day for B2 with $30$~kWh/BS at $\rho=100$~USD/t\COtwo.

%=====================================================================%
\subsection{Outage-backup reserve and two-stage separation gap}\label{sec:res_reserve}
%=====================================================================%

\begin{figure}[t]
\centering
\includegraphics[width=0.95\columnwidth]{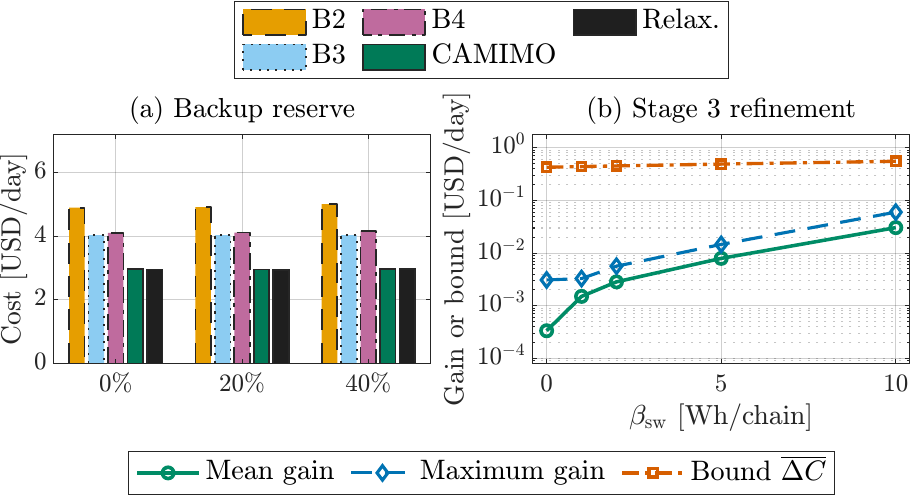}
\caption{Effect of backup reserve on daily operating cost in panel~(a) and of chain-switching energy on Stage~3 gain in panel~(b), over 20 CAISO days ($15$~kWh/BS LFP, $\rho=28.76$~USD/t\COtwo, $\epscap=0.05$). Reserve changes have little effect on cost. Every observed refinement gain satisfies its instance-specific bound~\eqref{eq:prop_gap}. Panel~(b) plots the mean bound.}
\label{fig:reserve_sep}
\end{figure}

Mandatory 20\% to 40\% telecom outage-backup reserves leave daily operating cost and carbon emissions nearly unchanged. Across 20 CAISO days (seed~4) and $\thetar \in \{0, 0.20, 0.40\}$ ($15$~kWh LFP), $20\%$ reserve gives $\$2.959$/day ($15.52$~kg\COtwo/day) versus $\$2.960$/day at $0\%$ (\figref{fig:reserve_sep}(a)), and $40\%$ reserve adds only $\$0.016$/day ($\$2.976$/day, $15.79$~kg\COtwo/day) because Rainflow wear already keeps cycling near $25\%$ depth at $\rho = 28.76$~USD/t\COtwo.

Stage~3 shadow-price refinement gains vanish on every nonnegative-price day without switching cost and lie beneath the bound $\overline{\Delta C}$ of Proposition~\ref{prop:separation}(ii) across positive switching penalties and uncapped negative-price absorption. Simultaneous MILP verification ($10^{-9}$ MIP gap) on 30 decoupled instances ($T = 8, B = 1, J = 8, |\cM| = 4$) gives $|\Cts - C^\star| < 10^{-7}$, and all 40 signed-price coupled instances ($T = 6, B = 2, J = 8, \betasw \in \{0, 3, 8\}$~Wh/chain, $\epscap \in \{0, 0.05, \infty\}$) satisfy $0 \le \Cts - C^\star \le \overline{\Delta C}$. On the 7-cell benchmark ($\betasw = 0, \epscap = 0.05$), $\Cts - \Ccam$ averages $\$0.00034$/day versus $\overline{\Delta C} = \$0.43$/day (\figref{fig:reserve_sep}(b), zero on 15 nonnegative-price days and $\le \$0.0031$/day in spring), rising to $\$0.0305$ versus $\$0.555$/day at $\betasw = 10$~Wh/chain. Uncapped absorption ($\epscap = \infty$) yields a mean gain of $\$0.0755$/day, with a maximum of $\$0.652$/day on Apr.~27. A resistive heater on the DC bus could absorb the same curtailed power without radiating co-channel interference.

%=====================================================================%
\subsection{Computational scaling and model stress tests}\label{sec:res_stress}
%=====================================================================%

\begin{figure}[t]
\centering
\includegraphics[width=0.95\columnwidth]{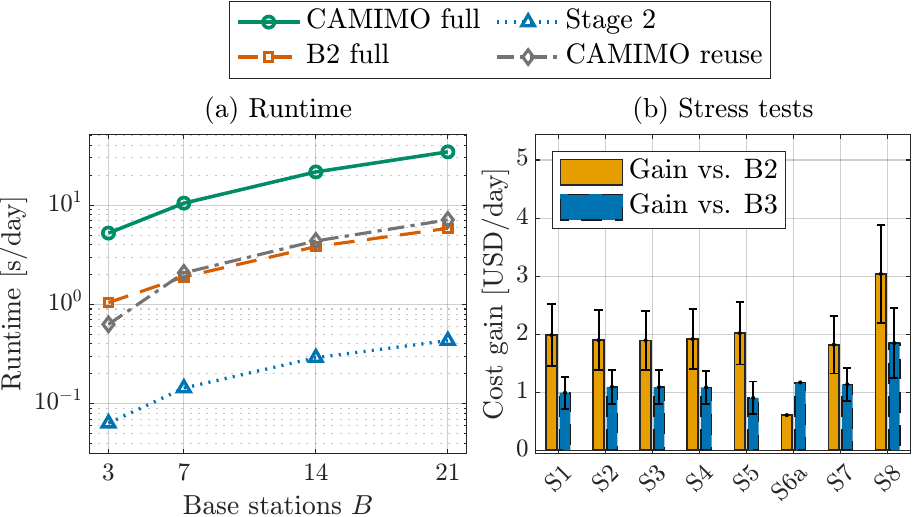}
\caption{Runtime over four seasonal days in panel~(a), separating uncached full solves, scenario reuse, and Stage~2 alone ($J=16$). Panel~(b) shows paired cost gains with day-level 95\% intervals for forecast errors (S1), nonlinear PA (S2), uniform link attenuation (S3), imperfect CSI (S4), coarser wear segments and lower efficiency (S5), a five-day horizon (S6a, one observation), switching penalties (S7), and marginal emissions (S8). All perturbations keep positive mean gains over B2 and B3.}
\label{fig:runtime_stress}
\end{figure}

Per-site battery dispatch takes about $21$~ms per BS over the tested network sizes, while full scheduling includes multi-cell radio optimization. In single-threaded MATLAB~R2024b on an Intel Core i9-14900KS, full solves with cleared result caches take $5.24$, $10.48$, $21.63$, and $34.46$~s/day for $B\in\{3,7,14,21\}$, versus $0.63$, $2.08$, $4.37$, and $7.12$~s with scenario reuse (\figref{fig:runtime_stress}(a)). Stage~2 alone takes $64$, $144$, $291$, and $432$~ms. The larger networks tile the seven-cell scenario with $-25$~dB inter-cluster gain. At $B=7$, increasing $J$ from $4$ through $16$ to $32$ raises Stage~2 runtime from $35$ through $143$ to $2336$~ms.

Paired gains over storage-only B2 and muting-only B3 persist under day-ahead forecast errors (S1), a chained multi-day horizon (S6a), and marginal emission factors (S8). S1 uses five realizations per day: Gaussian AR(1) price and carbon errors with coefficient $0.7$, scaled by $25\%$ of daily price standard deviation and $15\%$ of carbon intensity, plus independent $20\%$ Gaussian traffic errors, with negative carbon and traffic values clipped to zero. Stage~1 then adapts to realized demand, with battery discharge clamped to actual site load and terminal SoC settled. CAMIMO averages $\$3.05$/day and saves $\$1.98\pm0.53$/day over B2 and $\$0.99\pm0.28$/day over B3 (\figref{fig:runtime_stress}(b)). S6a concatenates five sampled April profiles (475 slots without daily resets), with gains of $\$0.60$ and $\$1.17$/day. S8 uses an assumed marginal-emission proxy rising linearly from $0$ at LMPs below $\$0.005$/kWh to $0.43$~kg\COtwo/kWh above $\$0.035$/kWh. At $\rho=100$~USD/t\COtwo, its gains are $\$3.04\pm0.85$/day over B2 and $\$1.85\pm0.61$/day over B3.

Hardware, propagation, storage, and power-plant perturbations in tests S2--S5, S6b, and S7 retain positive paired cost gains. S2 uses Doherty PA draw $M_{t,b}\lamPA\Ppamax^{1-\alpha}(\Ptx_{t,b}/M_{t,b})^\alpha$ with $\alpha=0.75$ and $\lamPA=4.2$~\cite{PeschieraEtAlOptimizingTimeSpacePowerDomain2026}. In S3, we scale all link gains by $0.63$ without modeling spatial covariance. S4 sets $\vartheta_{b,\ell}=0.80$, while S5 uses $J=4$ and $\eta_{\mathrm{c}}=\eta_{\mathrm{d}}=0.86$. Across these four tests, gains range from $\$1.89$ to $\$2.02$/day over B2 and $\$0.90$ to $\$1.09$/day over B3, with all paired 95\% intervals above zero (\figref{fig:runtime_stress}(b)). At $\betasw=15$~Wh/chain, S7 saves $\$1.82\pm0.49$/day and $\$1.14\pm0.29$/day after charging switching energy to all methods, with B3 selecting chains in each slot without switching-aware smoothing. Lossless bidirectional export in S6b reduces cluster cost from $\$2.96$ to $\$2.39$/day, an extra $\$0.081$/day per BS. Non-exporting operation retains $85.2\%$ of its cost savings and $94.9\%$ of its carbon reduction relative to B0.
%%%%%%%%%%%%%%%%%%%%%%%%%%%%%%%%%%%%%%%%%%%%
\section{Discussion and practical considerations}\label{sec:discussion}
%%%%%%%%%%%%%%%%%%%%%%%%%%%%%%%%%%%%%%%%%%%%

In this section, we discuss practical questions and modeling assumptions that arise when combining massive MIMO chain muting with site battery storage. They span controller timescales, grid export, array sizing, tariffs, forecasts, model fidelity, and edge computing.

%=====================================================================%
\subsection{Coordination across wireless and power timescales}\label{sec:disc_oran}
%=====================================================================%

Separating fast wireless subarray muting from 15-minute battery dispatch coordinates disparate hardware timescales without a real-time cross-layer mixed-integer solver. Whereas~\eqref{eq:prob_joint} is an offline benchmark, an open-RAN deployment could run chain muting in the near-real-time RAN intelligent controller over the O-RAN E2 interface~\cite{PoleseEtAlUnderstandingORANArchitecture2023} (or inside each distributed unit when cells decouple). Each site controller could then solve Stage~2 from forecasted load as an LP in about $21$~ms, branching only if overlap arises on nonpositive-price slots and exchanging shadow prices only under negative-price absorption, switching costs, or cross-cell asymmetry.

%=====================================================================%
\subsection{Unidirectional tower rectifiers versus grid export}\label{sec:disc_rectifier}
%=====================================================================%

Standard unidirectional telecom rectifiers capture most of the cost savings and nearly all of the carbon savings of an idealized bidirectional grid-tie export inverter. The modeled power plant feeds a $-48$~V DC bus via AC-to-DC rectifiers~\cite{ETSIEN300132PowerSupplyInterface2024} without inverters, anti-islanding relays, or export agreements~\cite{ElAmineEtAlBatteryAwareGreenCellularNetworks2021,TangEtAlReusingBackupBatteriesBESSPower2021}. Throttling rectifier import toward zero during evening gas ramps displaces local BS load, capturing $85.2\%$ of the operating cost savings and $94.9\%$ of the \COtwo{} cuts of bidirectional export; the remaining $\$0.081$/day per BS is the modeled operating gain available to offset inverter and interconnection costs.

%=====================================================================%
\subsection{When chain muting flattens battery sizing}\label{sec:disc_sizing}
%=====================================================================%

Active chain muting prevents over-sizing base-station batteries on 64- and 128-antenna upgrades whenever evening traffic stays short of full-array saturation. Always-on chains add $\Ptran + \Pchain$ of continuous draw, whereas interior ZF muting removes $\Pchain$ from~\eqref{eq:prop_slope} for coverage-limited or daytime-peaking cells with $M^\dagger_{t,b} < \Mmax$ on $\cT_{\mathsf{dirty}}$. If evening traffic or broadcast beam-sweeping saturates all $\Mmax$ chains across $\cT_{\mathsf{dirty}}$ (or millisecond bursts prevent muting), active MCPA bias returns and required capacity reverts to the always-on slope.

%=====================================================================%
\subsection{Wholesale pass-through pricing versus retail demand charges}\label{sec:disc_tariffs}
%=====================================================================%

Commercial retail electricity tariffs with monthly peak-demand charges can penalize uncapped midday battery charging spikes that wholesale pass-through pricing rewards. Our nominal model prices electricity at wholesale nodal LMPs and omits retail per-kWh delivery charges and monthly peak-power demand charges ($\$/\text{kW}$). Under a retail time-of-use tariff, the delivery charge per kWh offsets negative wholesale prices. Monthly demand charges or the finite power rating of the site rectifiers can also penalize uncapped $0.5$C charging spikes ($57$~kW across seven BSs in \figref{fig:seasonal}(d)) enough to offset the $\$0.154$/day per-BS gain over muting alone without peak-shaving caps.

%=====================================================================%
\subsection{Day-ahead forecast errors and marginal carbon signals}\label{sec:disc_forecasts}
%=====================================================================%

Day-ahead forecast errors can reduce battery arbitrage gains, while hourly grid-average carbon intensity does not measure marginal emissions savings~\cite{HawkesEstimatingMarginalCO2EmissionsRates2010,SilerEvansEtAlMarginalEmissionsFactorsUSElectricity2012,ValenzuelaEtAlDynamicLocationalMarginalEmissions2024}. Under uncertainty, day-ahead schedules can charge before lower-than-forecast midday prices or hit $\min(\pdis_{t,b}, \Pcomm_{t,b})$ at light evening load, whereas slot-level muting adapts immediately to realized demand. Hourly grid averages can obscure zero-emission curtailment ($0$~kg\COtwo/kWh) versus evening gas peakers, motivating rolling-horizon control with marginal emission feeds~\cite{ValenzuelaEtAlDynamicLocationalMarginalEmissions2024}.

%=====================================================================%
\subsection{Radio hardware, embodied carbon, and electro-thermal assumptions}\label{sec:disc_hardware}
%=====================================================================%

Tractable power-amplifier, channel, and isothermal Rainflow models omit nonlinear radio hardware behaviors, battery manufacturing emissions, and temperature-accelerated calendar fade. Nonlinear Doherty PA back-off and orthogonal frequency-division multiplexing (OFDM) symbol micro-sleep alter light-load savings~\cite{PeschieraEtAlOptimizingTimeSpacePowerDomain2026}, while spatial correlation and unequal subband widths limit the accuracy of~\eqref{eq:sys_sinr}. Our operational scope also omits manufacturing \COtwo{} on added capacity and warm-cabinet or resting-SoC fade on $20\%$--$40\%$ reserves, leaving embodied carbon, electro-thermal aging, co-located solar, and cell-free fronthaul pools~\cite{ParkChaeEnergyEfficiencyOptimizationDistributedMIMO2026} open.

%=====================================================================%
\subsection{Edge computing and physical AI at base-station sites}\label{sec:disc_physical_ai}
%=====================================================================%

Co-locating edge data centers at cellular sites for physical artificial intelligence (AI) workloads turns each base station into a combined communication, sensing, and computation load on the site power plant. Emerging virtualized and open-RAN sites host accelerators alongside baseband units~\cite{PoleseEtAlUnderstandingORANArchitecture2023,ParkChaeEnergyEfficiencyOptimizationDistributedMIMO2026} to serve robots, autonomous vehicles, drones, industrial automation, and real-time sensing under tight control-loop latencies. For slot-bound inference and sensing tasks, adding edge accelerator power to $\Pcomm_{t,b}$ on the unidirectional DC bus raises the evening battery discharge ceiling in~\eqref{eq:sys_grid} while preserving two-stage separation in Proposition~\ref{prop:separation} whenever joint radio-and-compute slot power is minimized under nonnegative prices, $\betasw = 0$, and decoupled sites. By contrast, deferring elastic model updates into negative-price solar hours or migrating inference across neighboring edge sites~\cite{RadovanovicEtAlCarbonAwareComputingDatacenters2023} couples slots and cells, while sustained evening compute power increases required battery capacity beyond the radio-only slope in~\eqref{eq:prop_slope}.
%%%%%%%%%%%%%%%%%%%%%%%%%%%%%%%%%%%%%%%%%%%%
\section{Conclusions}\label{sec:conclusion}
%%%%%%%%%%%%%%%%%%%%%%%%%%%%%%%%%%%%%%%%%%%%

We developed a three-stage scheduling framework that coordinates massive MIMO chain muting with aging-aware battery charging and discharging on cellular base stations with unidirectional DC power plants. Minimizing slot radio power before scheduling storage is globally optimal under nonnegative carbon-adjusted prices, zero switching cost, and decoupled cells. Under negative prices, switching costs, and inter-cell coupling, we bounded the optimality gap.

Across seasons, chemistries, and array sizes, antenna muting reduced emissions with little battery cycling when daily carbon-adjusted price spreads were narrow and complemented stored midday power during evening gas ramps. On the California benchmark with installed $15$~kWh packs, CAMIMO cut operating cost and grid \COtwo{} by $39.8\%$ and $37.7\%$ over storage alone, and by $26.7\%$ and $20.3\%$ over muting alone. Estimated LFP life rose from $14.7$ to $16.3$ years under the stated life-loss assumptions. Muting also reduced the battery-sizing slope in the interior activation regime. Future work will address joint communication, sensing, and edge-compute scheduling for physical AI workloads, alongside stochastic marginal-emission control, demand-charge caps, embodied carbon, and electro-thermal aging.
%%%%%%%%%%%%%%%%%%%%%%%%%%%%%%%%%%%%%%%%%%%%
\appendix[Proof of Proposition~\ref{prop:separation}]\label{sec:appendix_proof}
%%%%%%%%%%%%%%%%%%%%%%%%%%%%%%%%%%%%%%%%%%%%

Complete feasibility, segment-capacity, and objective-telescoping steps establish exact two-stage separation and the signed-price breakdown bound in Proposition~\ref{prop:separation}. Let $\Xi$ denote any feasible schedule of~\eqref{eq:prob_joint} with slot communication power $q_{t,b} = \Pcomm_{t,b}(M_{t,b}, \Ptx_{t,b})$ and net grid import $\pgrid_{t,b} = q_{t,b} + \pch_{t,b} - \pdis_{t,b} \ge 0$, and let $(\bMts_t, \bWts_t, \buts_t)$ denote the Stage~1 slot solution with site power $\Pcommts_{t,b}$.

\begin{proof}[Proof of Proposition~\ref{prop:separation}]
Fix any BS $b \in \cB$ and compare $V_b(\bPcommts_b)$ against the single-site storage cost at load vector $\mathbf{q}_b$ under $(\mathbf{p}^{\mathsf{ch}}_b, \mathbf{p}^{\mathsf{dis}}_b, \mathbf{e}_b, \mathbf{z}_b)$. Because~\eqref{eq:sys_excl} enforces $\min(\pch_{t,b}, \pdis_{t,b}) = 0$ in every slot $t \in \cT$, any slot in which $(\pch_{t,b}, \pdis_{t,b})$ violates the non-exporting ceiling at load $\Pcommts_{t,b}$ must be a pure discharging slot ($\pch_{t,b} = 0$) with excess aggregate discharge
\begin{align}
  r^{\mathsf{dis}}_{t,b} = \left(\pdis_{t,b} - \Pcommts_{t,b}\right)_{\!+} \le \left(q_{t,b} - \Pcommts_{t,b}\right)_{\!+}.
  \label{eq:app_ddis}
\end{align}
Decompose $r^{\mathsf{dis}}_{t,b} = \sum_{j=1}^J r^{\mathsf{dis}}_{t,b,j}$ across segments with $0 \le r^{\mathsf{dis}}_{t,b,j} \le \pdis_{t,b,j}$ and set $\hat{p}^{\mathsf{dis}}_{t,b,j} = \pdis_{t,b,j} - r^{\mathsf{dis}}_{t,b,j}$, so aggregate pruned discharge $\hat{p}^{\mathsf{dis}}_{t,b} = \pdis_{t,b} - r^{\mathsf{dis}}_{t,b}$ satisfies $0 \le \hat{p}^{\mathsf{dis}}_{t,b} \le \min(P^{\mathsf{dis}}_{\mathsf{max},b}, \Pcommts_{t,b})$.

We construct pruned segment charging powers $\hat{p}^{\mathsf{ch}}_{t,b,j} = \pch_{t,b,j} - r^{\mathsf{ch}}_{t,b,j}$ with $0 \le r^{\mathsf{ch}}_{t,b,j} \le \pch_{t,b,j}$ iteratively over elementary steps of internal energy $\epsilon > 0$ until all prescribed reductions $(\tau/\eta_{\mathrm{d}})r^{\mathsf{dis}}_{t_0,b,j} > 0$ are exhausted. Each step pairs a discharge reduction at $(t_0, j)$ with an equal internal-energy charge reduction at a slot-segment pair $(\tilde{t}, \tilde{j})$:
\begin{align}
  \frac{\tau}{\eta_{\mathrm{d}}}\,\pdis_{t_0,b,j} \leftarrow \frac{\tau}{\eta_{\mathrm{d}}}\,\pdis_{t_0,b,j} - \epsilon, \qquad
  \tau\,\eta_{\mathrm{c}}\,\pch_{\tilde{t},b,\tilde{j}} \leftarrow \tau\,\eta_{\mathrm{c}}\,\pch_{\tilde{t},b,\tilde{j}} - \epsilon.
  \label{eq:app_step}
\end{align}
At any step with remaining reduction on $(t_0, j)$, consider two cases on the current feasible trajectories $(e_{t,b,i})_{t,i}$. First, if segment $j$ has remaining charging at some later slot $t > t_0$, let $t^+ > t_0$ be the smallest such slot and set $(\tilde{t}, \tilde{j}) = (t^+, j)$. Because zero charging occurs in segment $j$ on $\{t_0+1,\dots,t^+-1\}$, segment energy is nonincreasing on the interval $\{t_0+1,\dots,t^+\}$ and obeys $e_{t',b,j} \le e_{t_0+1,b,j} = e_{t_0,b,j} - (\tau/\eta_{\mathrm{d}})\pdis_{t_0,b,j} < \bar{e}_{b,j}$ for every $t'$ in the interval. Choosing the step size
\begin{align}
  \epsilon = \min\!\left(\frac{\tau}{\eta_{\mathrm{d}}}\,r^{\mathsf{dis}}_{t_0,b,j},\ \tau\,\eta_{\mathrm{c}}\,\pch_{t^+,b,j},\ \bar{e}_{b,j} - e_{t_0+1,b,j}\right) > 0
  \label{eq:app_eps1}
\end{align}
in~\eqref{eq:app_step} raises $e_{t',b,j}$ by $+\epsilon \le \bar{e}_{b,j} - e_{t_0+1,b,j}$ on $\{t_0+1,\dots,t^+\}$ while preserving $e_{t,b,j} \in [0, \bar{e}_{b,j}]$ and terminal energy $e_{T+1,b,j}$.

Second, if $\pch_{t,b,j} = 0$ for all $t > t_0$, then $e_{t',b,j} \le e_{t_0+1,b,j} < \bar{e}_{b,j}$ for all $t' \in \{t_0+1,\dots,T+1\}$. Before fixing $\epsilon$, observe from $\sum_{i=1}^J e_{T+1,b,i} = \sum_{i=1}^J e_{1,b,i}$ that either some segment $j' \in \cJ$ satisfies $e_{T+1,b,j'} > e_{1,b,j'} \ge 0$ (hence has a last charging slot $t^- \in \cT$ with $\pch_{t^-,b,j'} > 0$ and $e_{t',b,j'} \ge e_{T+1,b,j'} > 0$ on $\{t^-+1,\dots,T+1\}$), or else $e_{T+1,b,i} = e_{1,b,i}$ for all $i \in \cJ$. In the first subcase, we set $(\tilde{t}, \tilde{j}) = (t^-, j')$ and choose
\begin{align}
  \epsilon = \min\!\left(\frac{\tau}{\eta_{\mathrm{d}}}\,r^{\mathsf{dis}}_{t_0,b,j},\ \bar{e}_{b,j} - e_{t_0+1,b,j},\ e_{T+1,b,j'} - e_{1,b,j'},\ \tau\,\eta_{\mathrm{c}}\,\pch_{t^-,b,j'}\right) > 0,
  \label{eq:app_eps2a}
\end{align}
so~\eqref{eq:app_step} preserves all segment bounds $[0, \bar{e}_{b,i}]$ and $\sum_{i=1}^J e_{T+1,b,i} = \frac{1}{2}\Euse_b$. In the second subcase ($e_{T+1,b,j} = e_{1,b,j}$ with $(\tau/\eta_{\mathrm{d}})\pdis_{t_0,b,j} > 0$ and zero charging after $t_0$), segment $j' = j$ necessarily has a last charging slot $t^- < t_0$ with $\pch_{t^-,b,j} > 0$ and $e_{t',b,j} \ge e_{t_0,b,j} \ge (\tau/\eta_{\mathrm{d}})\pdis_{t_0,b,j} > 0$ on $\{t^-+1,\dots,t_0\}$. Setting $(\tilde{t}, \tilde{j}) = (t^-, j)$ with step size
\begin{align}
  \epsilon = \min\!\left(\frac{\tau}{\eta_{\mathrm{d}}}\,r^{\mathsf{dis}}_{t_0,b,j},\ \tau\,\eta_{\mathrm{c}}\,\pch_{t^-,b,j}\right) > 0
  \label{eq:app_eps2b}
\end{align}
lowers $e_{t',b,j}$ by $-\epsilon$ only on $\{t^-+1,\dots,t_0\}$ while leaving $e_{T+1,b,j} = e_{1,b,j}$ unchanged.

Terminating in finitely many steps yields feasible trajectories $(\hat{e}_{t,b,j}, \hat{p}^{\mathsf{ch}}_{t,b,j}, \hat{p}^{\mathsf{dis}}_{t,b,j})$ satisfying~\eqref{eq:sys_soc}--\eqref{eq:sys_grid} with original binaries $z_{t,b}$, pointwise lower wear $\sum_{t,j} \tau\cdeg_{b,j}\hat{p}^{\mathsf{dis}}_{t,b,j} \le \sum_{t,j} \tau\cdeg_{b,j}\pdis_{t,b,j}$, and aggregate round-trip balance $r^{\mathsf{ch}}_{t,b} = \sum_{j=1}^J r^{\mathsf{ch}}_{t,b,j}$ satisfying
\begin{align}
  \sum_{t \in \cT} r^{\mathsf{ch}}_{t,b} = \frac{1}{\eta_{\mathrm{c}}\,\eta_{\mathrm{d}}} \sum_{t \in \cT} r^{\mathsf{dis}}_{t,b}.
  \label{eq:app_dch}
\end{align}

Comparing pruned import $\hat{p}^{\mathsf{grid}}_{t,b} = \Pcommts_{t,b} + \hat{p}^{\mathsf{ch}}_{t,b} - \hat{p}^{\mathsf{dis}}_{t,b} \ge 0$ against $\pgrid_{t,b} = q_{t,b} + \pch_{t,b} - \pdis_{t,b}$ gives $\hat{p}^{\mathsf{grid}}_{t,b} - \pgrid_{t,b} = (\Pcommts_{t,b} - q_{t,b}) - r^{\mathsf{ch}}_{t,b} + r^{\mathsf{dis}}_{t,b}$. Under part~(i), $\pitilde_{t,b} \ge 0$, $\betasw = 0$, and decoupled cell sets ensure $\Pcommts_{t,b} \le q_{t,b}$ in every slot, while $\hat{p}^{\mathsf{grid}}_{t,b} = 0 \le \pgrid_{t,b}$ when $r^{\mathsf{dis}}_{t,b} > 0$ and $\hat{p}^{\mathsf{grid}}_{t,b} - \pgrid_{t,b} = (\Pcommts_{t,b} - q_{t,b}) - r^{\mathsf{ch}}_{t,b} \le 0$ when $r^{\mathsf{dis}}_{t,b} = 0$. Weighting by $\pitilde_{t,b} \ge 0$ with nonincreasing wear proves $V_b(\bPcommts_b) \le V_b(\mathbf{q}_b)$ for all $b \in \cB$, giving $\Cts = C^\star$ (with $j' = j$ in Case~2 also preserving $e_{T+1,b,j} = e_{1,b,j}$).

Under part~(ii), writing $\pitilde_{t,b} = \pitilde^+_{t,b} - \pitilde^-_{t,b}$ and using $\Pcommts_{t,b} - q_{t,b} \le \DPmc_{t,b} - (q_{t,b} - \Pcommts_{t,b})_+$ ($q_{t,b} \ge \Pcommlo_{t,b}$ if $\Pcommts_{t,b} > q_{t,b}$) gives $\pitilde^+_{t,b}(\hat{p}^{\mathsf{grid}}_{t,b} - \pgrid_{t,b}) \le \pitilde^+_{t,b}\DPmc_{t,b}$ via~\eqref{eq:app_ddis} and $-r^{\mathsf{ch}}_{t,b} \le 0$. On $-\pitilde^-_{t,b}$, $q_{t,b} - \Pcommts_{t,b} \le \DPabs_{t,b}$ and $r^{\mathsf{dis}}_{t,b} \le \DPabs_{t,b}$ yield $-\pitilde^-_{t,b}(\hat{p}^{\mathsf{grid}}_{t,b} - \pgrid_{t,b}) \le \pitilde^-_{t,b}(\DPabs_{t,b} - r^{\mathsf{dis}}_{t,b}) + \pitilde^-_{t,b}r^{\mathsf{ch}}_{t,b}$ with $\DPabs_{t,b} - r^{\mathsf{dis}}_{t,b} \ge 0$. Summing over $t \in \cT$, bounding $\pitilde^-_{t,b} \le \max_{t'} \pitilde^-_{t',b} \le \bar{\pitilde}^-_b$, canceling $-\bar{\pitilde}^-_b\sum_t r^{\mathsf{dis}}_{t,b}$ via~\eqref{eq:app_dch}, and adding $\sum_{t \ge 2, b} (\betasw / 1000)\pitilde^+_{t,b}|\Mts_{t,b} - \Mts_{t-1,b}|$ proves~\eqref{eq:prop_gap}.
\end{proof}
\section*{Acknowledgment}
The authors acknowledge the use of Google Antigravity to assist with simulation and verification workflows, figure generation, and manuscript preparation and editing, alongside generative AI coding assistants used during independent code review. All mathematical formulations, proofs, numerical experiments, and conclusions were directed and verified by the authors, who assume full responsibility for the content of this article.

\bibliographystyle{IEEEtran}
\bibliography{JP_carbon_mimo}

\end{document}

%% file: JP_math.tex
\providecommand{\bx}{\mathbf{x}}           % transmit signal
\providecommand{\bW}{\mathbf{W}}           % linear receiver / combiner
\providecommand{\bI}{\mathbf{I}}           % identity
\providecommand{\bR}{\mathbf{R}}           % correlation / covariance

\providecommand{\Trans}{{\scriptscriptstyle\mathsf{T}}}

\providecommand{\SINR}{\mathsf{SINR}}

\providecommand{\No}{N_0}

\providecommand{\fc}{f_{\mathrm{c}}}

\providecommand{\cS}{\mathcal{S}}

\providecommand{\figref}[1]{Fig.~\ref{#1}}
\providecommand{\secref}[1]{Section~\ref{#1}}
\providecommand{\tabref}[1]{Table~\ref{#1}}
\newcommand{\cB}{\mathcal{B}}               % set of base stations
\newcommand{\cL}{\mathcal{L}}               % set of spatial zones
\newcommand{\cT}{\mathcal{T}}               % set of time slots
\newcommand{\cM}{\mathcal{M}}               % set of active chain counts
\newcommand{\cMact}{\mathcal{M}_{\mathsf{act}}} % positive active chain set
\newcommand{\cJ}{\mathcal{J}}               % set of Rainflow aging segments
\newcommand{\bg}{\mathbf{g}}                % channel vector
\newcommand{\bh}{\mathbf{h}}                % small-scale Rayleigh vector
\newcommand{\bff}{\mathbf{f}}               % precoding vector (\bf is taken by LaTeX)
\newcommand{\bM}{\mathbf{M}}                % active chain vector
\newcommand{\bu}{\mathbf{u}}                % PSD vector
\newcommand{\Mmax}{M_{\mathsf{max}}}        % installed chains per BS
\newcommand{\Mmin}{M_{\mathsf{min}}}        % minimum active chains when on
\newcommand{\Kmax}{K_{\mathsf{max}}}        % max co-scheduled users per subband
\newcommand{\Wtot}{W_{\mathsf{tot}}}        % total system bandwidth
\newcommand{\Pcomm}{P^{\mathsf{comm}}}      % BS communication electrical power
\newcommand{\Ptx}{P^{\mathsf{tx}}}          % BS total RF transmit power
\newcommand{\Pbsmax}{P^{\mathsf{BS}}_{\mathsf{max}}} % max BS RF output power
\newcommand{\Ppamax}{P_{\mathsf{PA},\mathsf{max}}}   % per-chain PA ceiling
\newcommand{\Pfix}{P_{\mathsf{fix}}}        % installed hardware static floor
\newcommand{\Ptran}{P_{\mathsf{tran}}}      % per-installed-transceiver static power
\newcommand{\Pchain}{P_{\mathsf{chain}}}    % per-active-chain static power
\newcommand{\Psleep}{P_{\mathsf{sleep},0}}  % empty-slot idle power
\newcommand{\lamPA}{\lambda_{\mathsf{PA}}}  % PA and supply load slope
\newcommand{\COtwo}{\ensuremath{\mathrm{CO}_2}} % upright chemical formula CO2
\newcommand{\Nmax}{N_{\mathsf{max}}}        % maximum active zones across slots
\newcommand{\Ctot}{C_{\mathsf{tot}}}        % daily total carbon-and-aging cost
\newcommand{\Cts}{C_{\mathsf{2s}}}          % two-stage schedule cost
\newcommand{\Clb}{C_{\mathsf{LB}}}          % continuous-array relaxation lower bound
\newcommand{\Crel}{C_{\mathsf{rel}}}        % relaxed reference schedule cost
\newcommand{\Ccam}{C_{\mathsf{CAMIMO}}}     % three-stage CAMIMO cost
\newcommand{\Mts}{M^{\mathsf{2s}}}          % Stage-1 chain count
\newcommand{\bMts}{\mathbf{M}^{\mathsf{2s}}} % Stage-1 chain vector
\newcommand{\bWts}{\mathbf{W}^{\mathsf{2s}}} % Stage-1 subband bandwidth vector
\newcommand{\buts}{\mathbf{u}^{\mathsf{2s}}} % Stage-1 PSD vector
\newcommand{\Pcommts}{P^{\mathsf{comm},\mathsf{2s}}} % Stage-1 site power
\newcommand{\bPcommts}{\mathbf{P}^{\mathsf{comm},\mathsf{2s}}} % Stage-1 site power vector
\newcommand{\Pcommhi}{\overline{P}^{\mathsf{comm}}} % maximum site power
\newcommand{\Pcommlo}{\underline{P}^{\mathsf{comm}}} % single-cell zero-interference power
\newcommand{\DPabs}{\Delta P^{\mathsf{abs}}} % negative-price absorption headroom
\newcommand{\DPmc}{\Delta P^{\mathsf{MC}}}   % multi-cell interference power slack
\newcommand{\Dpinet}{\Delta\pitilde_{\mathsf{net}}} % single-cycle net price spread
\newcommand{\pgrid}{p^{\mathsf{grid}}}      % imported grid power
\newcommand{\pch}{p^{\mathsf{ch}}}          % battery charging power
\newcommand{\pdis}{p^{\mathsf{dis}}}        % battery discharging power
\newcommand{\Erate}{E^{\mathsf{rate}}}      % rated battery capacity
\newcommand{\Emin}{E^{\mathsf{min}}}        % backup reserve floor
\newcommand{\Euse}{E^{\mathsf{use}}}        % usable cycling capacity
\newcommand{\cdeg}{c^{\mathsf{deg}}}        % segment marginal aging cost
\newcommand{\pitilde}{\tilde{\pi}}          % carbon-adjusted electricity price
\newcommand{\epscap}{\varepsilon_{\mathsf{cap}}} % rate over-provisioning cap
\newcommand{\thetar}{\theta_{\mathsf{res}}} % backup reserve fraction
\newcommand{\betasw}{\beta_{\mathsf{sw}}}   % switching energy per chain
\providecommand{\cS}{\mathcal{S}}           % set of active subbands
\providecommand{\cR}{\mathcal{R}}           % feasible slot radio set
\newtheorem{proposition}{Proposition}
\newenvironment{proof}[1][\IEEEproofname]{\begin{IEEEproof}[#1]}{\end{IEEEproof}}